\documentclass[letterpaper,journal]{IEEEtran}
\usepackage[utf8]{inputenc}
\usepackage{xcolor}
\usepackage[T1]{fontenc}
\usepackage{url}
\usepackage{ifthen}
\usepackage{cite}
\usepackage{bm}
\usepackage[cmex10]{amsmath} 
\usepackage{amssymb}
\DeclareMathOperator*{\argmax}{arg\,max}
\usepackage{xcolor}
\newtheorem{lemma}{Lemma}
\newtheorem{proposition}{Proposition}
\newtheorem{remark}{Remark}
\usepackage{graphicx}
\usepackage{dblfloatfix}
\usepackage{comment}

\usepackage{algorithm}
\usepackage{algorithmic}

\usepackage[caption=false,font=footnotesize]{subfig}

\begin{document}
\title{Joint Routing and Reasoning-Budget Optimization for Heterogeneous LLM Services}

\author{Emre Ozbas and Melih Bastopcu%
\thanks{Emre Ozbas and Melih Bastopcu are with the Department of Electrical and Electronics Engineering, Bilkent University, Ankara 06800, T\"urkiye (e-mail: emre.ozbas@bilkent.edu.tr; bastopcu@bilkent.edu.tr).}%
\thanks{A part of this paper was presented at the 2026 IEEE International Symposium on Information Theory (ISIT), Guangzhou, China, June 28--July 3, 2026 \cite{ozbas2026isit}. This work was supported by the TÜBİTAK 2232-B program (Project No. 124C533).}}

\maketitle

\begin{abstract}

Large language model (LLM) inference services must balance response quality against the latency caused by reasoning at inference time. We study queueing-aware allocation of reasoning tokens across heterogeneous LLM servers that process several task types. Each server is modeled as an $\mathrm{M}/\mathrm{G}/1$ queue in which the reasoning-token budget of a query determines both its service time and its response accuracy. We jointly optimize static routing probabilities and the budget of every task type at every server to maximize a utility that weighs average accuracy against mean system time under token and stability constraints. Although the budget problem of a single server is strictly concave, routing changes the task mix and the service-time moments of each server, and the joint problem is nonconvex. We develop an alternating method in which every iterate is feasible and the utility never decreases. For fixed budgets, the routing problem is a sum of quadratic-over-affine ratios that is solved globally by branch-and-bound. For fixed routing, the budget problem separates into strictly concave problems across the servers. In experiments with three reasoning models and six benchmarks, the optimized static policy outperforms random routing and join-the-shortest-queue routing, and its measured utility agrees with the model prediction. In the same experiments, a routing rule that also uses queue-state information achieves a further gain when its budgets are suitably initialized.
\end{abstract}

\vspace{-0.4cm}
\section{Introduction}

\IEEEPARstart{L}{arge} language models (LLMs) are increasingly deployed as shared inference services that must process heterogeneous requests under stringent latency requirements. The computational cost of inference has motivated extensive work on efficient serving, including iteration-level scheduling \cite{yu2022orca}, memory-efficient key-value cache management \cite{kwon2023vllm}, chunked-prefill scheduling \cite{agrawal2024sarathi}, and disaggregated prefill and decoding \cite{zhong2024distserve}. These techniques improve how a given inference workload is executed. Reasoning models add a further degree of freedom, since the amount of reasoning can itself be controlled and affects both response quality and latency.

\begin{figure}[!t]
\centering
\includegraphics[width=0.9\columnwidth]{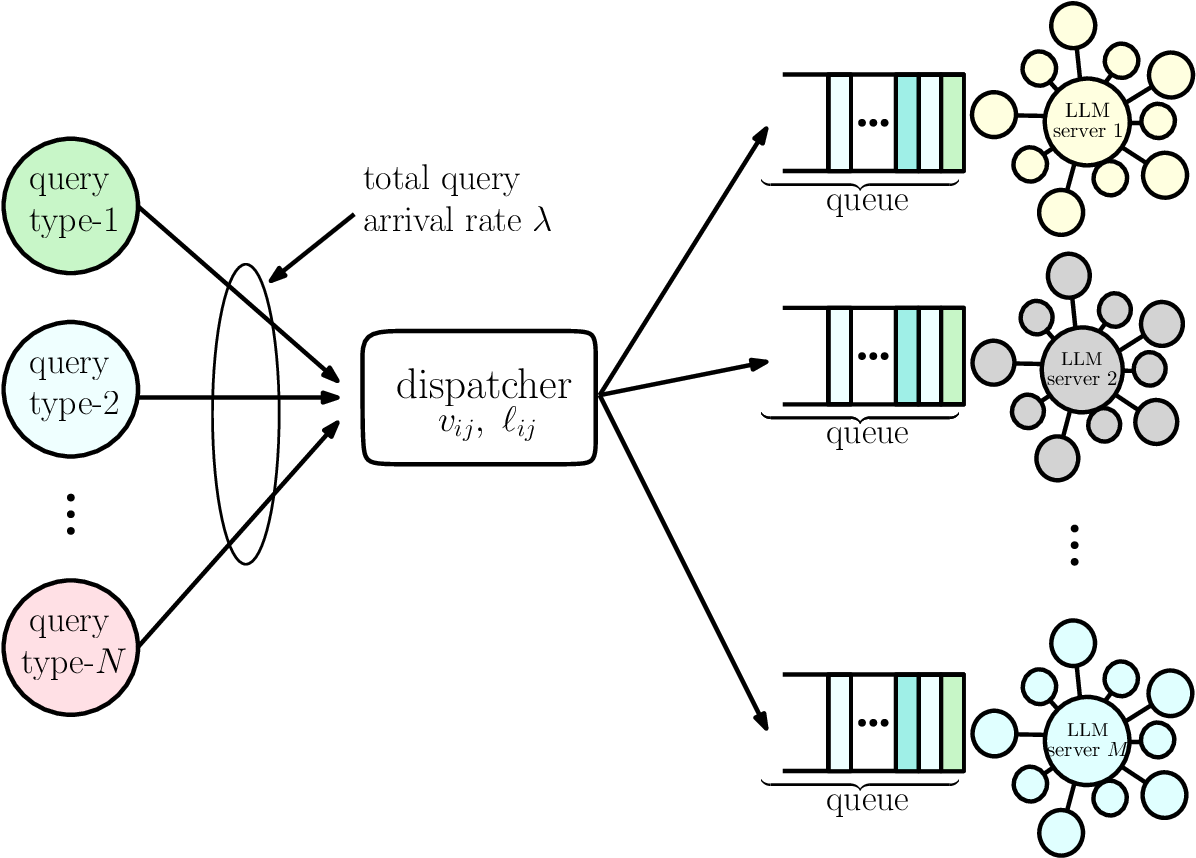}\vspace{-0.35cm}
\caption{System model with $M$ heterogeneous LLM servers. Type-$i$ queries arrive at rate $\lambda\pi_i$. The dispatcher routes a type-$i$ query to server $j$ with probability $v_{ij}$ and assigns it the reasoning-token budget $\ell_{ij}$. Each server serves its FIFO queue one query at a time.}
\label{fig:system_model}\vspace{-0.7cm}
\end{figure}

Studies on test-time scaling show that additional computation at inference time can improve reasoning accuracy, with a marginal benefit that depends on the difficulty of the query \cite{snell2025testtime}. The amount of reasoning can be enforced directly through budget forcing \cite{S1_STTS}, steered toward a prescribed budget \cite{li2026budgetguidance}, or distributed across problem instances under a compute constraint \cite{zhai2026adaptive}. In a shared service, however, the appropriate budget cannot be determined from the accuracy gain of an individual query alone. A larger budget lengthens the service time of that query and thereby delays the requests that wait for the same server. Additional reasoning thus creates a \emph{queueing externality}, a form of the trade-off between quality and congestion that is also studied in service operations \cite{hopp2007discretionary,anand2011quality,alizamir2013diagnostic}. Under first-in, first-out (FIFO) service, the resulting waiting time depends on the first two moments of the service time, and hence on how reasoning effort is distributed across task types. Since task types also gain differently from the same amount of reasoning, a uniform budget is generally inefficient.

The interplay between token lengths and queueing delay was examined in \cite{low_latency_LLM}, which models sequential LLM inference as an $\mathrm{M}/\mathrm{G}/1$ queue and optimizes a single output-token cap for all requests by trading a truncation-based quality score against the mean waiting time. In contrast, we assign a separate reasoning-token budget to each task type based on measured accuracy curves, and we choose these budgets to maximize a utility that weighs average accuracy against mean system time. In our prior work \cite{ozbas2026isit}, we studied this problem for a single server. We showed that the utility is strictly concave and derived a fixed-point characterization of the optimal budgets, a projected gradient method with an explicit step-size bound, and an integer rounding scheme, which we recall in Section~\ref{sec:optimal_allocation}.

The present paper extends this framework to the system in Fig.~\ref{fig:system_model}, where a dispatcher decides both which of several heterogeneous LLM servers processes a query and how many reasoning tokens the query receives. These two decisions are coupled, since the routing determines the load and the task mix of each server, while the budgets determine the resulting accuracy and service-time moments. Under static probabilistic routing, each server remains an $\mathrm{M}/\mathrm{G}/1$ queue, but the joint problem is nonconvex. The waiting-time term of each server contains the product of its traffic share and a weighted sum of the squared service times of its task types, and this product is generally an indefinite quadratic function of the routing fractions. Our main contributions beyond \cite{ozbas2026isit} are as follows:

\begin{itemize}
\item We formulate a heterogeneous multi-server model in which static routing and the reasoning-token budget of each task type at each server jointly determine the accuracy and the $\mathrm{M}/\mathrm{G}/1$ delay of every server, and we derive the system utility in closed form (Lemma~\ref{lem:multi_server_objective}, Section~\ref{sec:system_model}).

\item We show that, for fixed budgets, the routing problem is a sum of quadratic-over-affine ratios with positive numerators (Lemma~\ref{lem:sum_of_ratios}), which the branch-and-bound method of \cite{ji2012sum} solves to global $\varepsilon$-optimality. For fixed routing, the budget update separates into strictly concave problems across the servers, which we solve by projected gradient ascent with an exact projection. The resulting alternating method keeps every iterate feasible and the utility nondecreasing (Algorithm~\ref{alg:multi_alt}, Proposition~\ref{prop:monotone_multi}).

\item We evaluate the framework with three reasoning models and six benchmarks on a real deployment and in simulations across arrival rates (Section~\ref{sec:numerical_results}). In these experiments, the optimized static policy outperforms random routing, join-the-shortest-queue (JSQ) routing, and accuracy-greedy routing, and its measured utility agrees with the model prediction. We also evaluate empirically a dynamic routing rule that combines queue-state information with the proposed budget update, and it improves on the static policy when its budgets are suitably initialized.
\end{itemize}
\vspace{-0.12cm}
\section{Related Work}
\label{sec:related_work}
\subsection{LLM Serving Systems}
Orca \cite{yu2022orca} schedules at the iteration level, vLLM \cite{kwon2023vllm} manages key-value caches, Sarathi-Serve \cite{agrawal2024sarathi} chunks prefill, and DistServe \cite{zhong2024distserve} separates prefill and decoding. Unlike these execution-level improvements, we optimize reasoning-token workloads and their queueing effects.
\subsection{Inference-Time Reasoning and Compute Allocation}
Test-time scaling \cite{snell2025testtime}, budget forcing \cite{S1_STTS}, budget guidance \cite{li2026budgetguidance}, and adaptive allocation \cite{zhai2026adaptive} regulate reasoning computation. We additionally account for waiting imposed on other FIFO requests, which depends on the second service-time moment, not only mean compute.
\subsection{Queue-Aware LLM Inference and Model Routing}
Yang \emph{et al.} \cite{low_latency_LLM} optimize a common output cap in an $\mathrm{M}/\mathrm{G}/1$ queue; INFaaS \cite{romero2021infaas} and Proteus \cite{ahmad2024proteus} select accuracy--latency model variants, while \cite{nie2026queueing} studies stability with memory constraints. Instead, we  jointly control task-dependent reasoning and its system-wide delay.

FrugalGPT \cite{chen2024frugalgpt}, classification circuits \cite{khalaf2026circuits}, Hybrid LLM \cite{ding2024hybridllm}, and RouteLLM \cite{ong2025routellm} exploit heterogeneous model capabilities. MixLLM \cite{wang2025mixllm} and \cite{patel2026latencyrouting} consider latency; R2-Router \cite{xue2026r2routernewparadigmllm}, BEST-Route \cite{ding2025bestrouteadaptivellmrouting}, and RADAR \cite{fernandez2026radar} combine model selection and reasoning. LASER \cite{tang2026laser} adapts reasoning to load, and RouterWise \cite{kasnavieh2026routerwise} jointly allocates routing and GPUs. Against the accuracy--delay problem emphasized in \cite{mitzenmacher2025queueing}, our formulation explicitly incorporates budget-induced $\mathrm{M}/\mathrm{G}/1$ queueing externalities, while JSQ and dynamic routing serve as experimental benchmarks.

\vspace{-0.12cm}
\section{Heterogeneous Multi-Server System Model and Joint Problem}\label{sec:system_model}
\vspace{-0.15cm}
We formulate the heterogeneous multi-server utility and joint routing--budget problem and then recover the single-server case. Section~\ref{sec:optimal_allocation} analyzes this specialization; Section~\ref{sec:multi_server} uses the full model.
\vspace{-0.12cm}
\subsection{System Model}
\vspace{-0.1cm}

We consider an LLM inference service with $M$ heterogeneous parallel servers
that process $N$ task types. Each server represents a model--hardware pair and
processes at most one query at a time according to a nonpreemptive
first-in, first-out (FIFO) discipline. Queries assigned to different servers are processed independently.\footnote{This one-request-at-a-time model describes workers that do not make batch
requests, as in the deployment of Section~\ref{sec:numerical_results}, and it
yields exact expressions for the queueing delay. Serving engines with
continuous batching \cite{yu2022orca,kwon2023vllm} process several requests on a GPU at once, so the per-token time depends on the number of requests in service. Such systems require a different service model and are outside the scope of this paper. This separation follows \cite{low_latency_LLM}, which analyzes sequential inference with an $\mathrm{M}/\mathrm{G}/1$ model and batched inference with separate bulk-service models.} Queries arrive according to a Poisson process with rate $\lambda>0$. Each
query independently belongs to task type $i\in\{1,\dots,N\}$ with probability $\pi_i>0$, where $\sum_{i=1}^{N}\pi_i = 1.$ Thus, type-$i$ queries form a Poisson process with rate $\lambda\pi_i$.

The dispatcher observes the task type and routes the query before service.
Let $v_{ij}$ denote the probability of routing a type-$i$ query to server $j$,
where $i=1,\dots,N$ and $j=1,\dots,M$. We write the routing constraints as $\sum_{j=1}^{M}v_{ij} = 1$ for $i=1,\dots,N$  and $v_{ij}\geq 0$.  We assume that the routing decisions are independent across arrivals and do
not depend on the instantaneous queue states. We define the fraction of the
total arrival stream that consists of type-$i$ queries routed to server $j$ as $x_{ij} \triangleq \pi_i v_{ij}$ for  $i=1,\dots,N,$ and $j=1,\dots,M.$ Thus, we write the routing constraints in terms of $x_{ij}$ as
\begin{align}\label{eq:xij_constraints}\nonumber\\[-22pt]
\sum_{j=1}^{M}x_{ij} &= \pi_i,\qquad x_{ij}\geq 0,
\qquad i=1,\dots,N.
\\[-22pt]\nonumber
\end{align}
Since $\pi_i>0$, we recover the routing probability as
$v_{ij}=\frac{x_{ij}}{\pi_i}$. By Poisson splitting, the
type-$i$ queries routed to server $j$ form a Poisson process with rate
$\lambda x_{ij}$. In addition, the total arrival processes at the servers
are independent Poisson processes.

Let $\ell_{ij}$ denote the reasoning-token budget assigned to a type-$i$ query processed at server $j$. We enforce this budget with the budget-forcing mechanism of \cite{S1_STTS}, so that $\ell_{ij}$ is the exact length of the reasoning segment rather than an upper bound on it. The budget counts only the tokens of the reasoning segment, measured with the tokenizer of the model at server $j$, and excludes the prompt and the final answer. If the model attempts
to end its reasoning before $\ell_{ij}$ tokens, the end-of-thinking delimiter is suppressed and generation continues. Once the reasoning segment reaches $\ell_{ij}$ tokens, the delimiter is appended and the model generates its final answer. For $\ell_{ij}=0$, the delimiter is appended immediately, so the model answers without a reasoning segment. The implementation is described in
Section~\ref{sec:numerical_results}. For $i=1,\dots,N$ and
$j=1,\dots,M$, we write the implementable budgets as
\begin{align}\nonumber\\[-22pt]\label{eq:multi_integer_tokens}
\ell_{ij} &\in \{0,1,\dots,\ell_{\max}\},
\\[-22pt]\nonumber
\end{align}
where $\ell_{\max}\in\mathbb{Z}_{+}$ is the maximum reasoning-token budget. The servers can have different task-dependent service-time and accuracy
profiles. In accordance with the approximately linear dependence of inference time on the generated token length \cite{low_latency_LLM}, we model the service time of a type-$i$ query at server $j$ with budget $\ell_{ij}$ as
\begin{align}\nonumber\\[-22pt]
t_{ij}(\ell_{ij}) &= t_{0,ij}+c_{ij}\ell_{ij},
\label{eq:multi_tij}\\[-22pt]\nonumber
\end{align}
where $t_{0,ij}$ represents the fixed overhead associated with processing the input prompt (prefill phase) and $c_{ij}$ denotes the per-token
processing time for a type-$i$ query at server $j$.\footnote{We model the service time of a type-$i$ query at server $j$ with budget
$\ell_{ij}$ as the deterministic value $t_{ij}(\ell_{ij})$ which is the fitted mean
service time. Variations across requests with the same configuration, caused
by different prompt and answer lengths, are not modeled. Under this
assumption, the queueing expressions derived below are exact. However, in a real deployment, where such variations exist, these expressions
are approximations. A within-configuration variance $\sigma_{ij}^2$ that does
not depend on the budget can be included by adding it to $t_{ij}^2$ in the
second moments, and all results below remain valid with these moments.} We assume $t_{0,ij}>0$ and $c_{ij}>0$ for every task--server pair. Service times are measured in seconds, so $c_{ij}$ has units of seconds per reasoning token.

Similarly, the empirical accuracy curves reported in Section~\ref{sec:numerical_results} exhibit diminishing returns in accuracy with the number of reasoning tokens.
To capture this behavior, the probability of an accurate response for a type-$i$ query at server $j$   is modeled as
\begin{align}\nonumber\\[-21pt]
p_{ij}(\ell_{ij}) &= A_{ij}\left(1-e^{-b_{ij}\ell_{ij}}\right)+D_{ij},
\label{eq:multi_pij}\\[-21pt]\nonumber
\end{align}
where $A_{ij} \in (0,1]$ and $D_{ij} \in [0,1]$. The sum $A_{ij}+D_{ij}\leq1$ is the asymptotic saturation accuracy for task type $i$ at server $j$, and $b_{ij}>0$ controls the rate of approach to this value. Under the finite cap, the largest modeled accuracy is $p_{ij}(\ell_{\max})$. Next, we present the queueing dynamics for the system model described above. 
\vspace{-0.2cm}
\subsection{Queueing Dynamics and System Performance}
\vspace{-0.1cm}
We denote the fraction of the total arrival stream routed to server $j$ by $s_j \triangleq \sum_{i=1}^{N}x_{ij}$.
Then, we define the total query arrival rate at server $j$ as $\lambda_j$ given by  
\begin{align}
\nonumber\\[-21pt]
\lambda_j = \lambda s_j.
\label{eq:lambda_j}
\\[-21pt]\nonumber
\end{align}
Thus, server $j$ is active when $s_j>0$. The unnormalized service-time moments at server $j$ are 
\begin{align}
\bar{m}_j &\triangleq \sum_{i=1}^{N}x_{ij}t_{ij}(\ell_{ij}),
\label{eq:unnormalized_first_moment}\\
\bar{u}_j &\triangleq \sum_{i=1}^{N}x_{ij}t_{ij}^{2}(\ell_{ij}).
\label{eq:unnormalized_second_moment}
\end{align}
For an active server, a query belongs to task type $i$ with probability
$\frac{x_{ij}}{s_j}$. Thus, we find the first two moments of its service-time
random variable $S_j$ as
\begin{align}\label{eq:multi_service_moments}
\mathbb{E}[S_j] &= \frac{\bar{m}_j}{s_j},\qquad
\mathbb{E}[S_j^2]=\frac{\bar{u}_j}{s_j},\qquad s_j>0.
\end{align}
Each active server operates as an $\mathrm{M}/\mathrm{G}/1$ queue. Its
utilization and physical stability condition are given by
\begin{align}\label{eq:multi_stability}
\rho_j &\triangleq \lambda_j\mathbb{E}[S_j]=\lambda\bar{m}_j<1,
\qquad s_j>0.
\end{align}
Let $W_j$ denote the waiting time at server $j$. Under this condition,
substituting $(\ref{eq:multi_service_moments})$ into the
Pollaczek--Khinchine formula \cite{bertsekas1987data}, we find
\begin{align}\label{eq:multi_EWj}
\mathbb{E}[W_j] &= \frac{\lambda\bar{u}_j}
{2\left(1-\lambda\bar{m}_j\right)},
\qquad s_j>0.
\end{align}
Let $T_j$ denote the system time at server $j$, including its waiting and
service times. Thus, if $s_j>0$, we have
\begin{align}\label{eq:multi_ETj}
\mathbb{E}[T_j] &= \mathbb{E}[S_j]+\mathbb{E}[W_j] =\frac{\bar{m}_j}{s_j}
+\frac{\lambda\bar{u}_j}{2\left(1-\lambda\bar{m}_j\right)}.
\end{align}
If $s_j=0$, then $x_{ij}=0$ for all $i$, and we have
$\bar{m}_j=\bar{u}_j=0$. Such a server receives no queries and contributes
zero to the system-wide accuracy and system time. Its conditional service-time distribution and $\mathbb{E}[T_j]$ are left undefined.

Let $\mathrm{Acc}\in\{0,1\}$ denote the indicator random variable that a
randomly arriving query receives an accurate response, so that
$\mathbb{E}[\mathrm{Acc}]$ is the average response accuracy over all arrivals,
and let $\mathbb{E}[T]$ denote the mean system time over all arrivals. We
define the system utility as
\begin{align}\label{eq:multi_utility_general}
J(\mathbf{x},\boldsymbol{\ell}) &= \alpha\mathbb{E}[\mathrm{Acc}]-\mathbb{E}[T],
\end{align}
where $\alpha>0$ determines the relative weight assigned to response
accuracy. The weight $\alpha>0$ specifies the value of an accurate response in seconds-equivalent units. Thus, $J$ has units of seconds per arriving query when accuracy is expressed as a probability. In the following lemma, we find expressions for the two terms in
this utility.

\begin{lemma}
\label{lem:multi_server_objective}
Suppose that $\lambda\bar{m}_j<1$ for every active server. Then, the average
response accuracy, the mean system time, and the system utility are given by
\begin{align}
\mathbb{E}[\mathrm{Acc}] &= \sum_{j=1}^{M}\sum_{i=1}^{N}
x_{ij}p_{ij}(\ell_{ij}),
\label{eq:multi_acc}\\
\mathbb{E}[T] &= \sum_{j=1}^{M}\bar{m}_j
+\frac{\lambda}{2}\sum_{j=1}^{M}
\frac{s_j\bar{u}_j}{1-\lambda\bar{m}_j},
\label{eq:multi_delay}\\
J(\mathbf{x},\boldsymbol{\ell}) &= \alpha\sum_{j=1}^{M}\sum_{i=1}^{N}
x_{ij}p_{ij}(\ell_{ij})
-\sum_{j=1}^{M}\sum_{i=1}^{N}x_{ij}t_{ij}(\ell_{ij}) \nonumber\\
&\quad-\frac{\lambda}{2}\sum_{j=1}^{M}
\frac{\left(\sum_{i=1}^{N}x_{ij}\right)
\left(\sum_{i=1}^{N}x_{ij}t_{ij}^{2}(\ell_{ij})\right)}
{1-\lambda\sum_{i=1}^{N}x_{ij}t_{ij}(\ell_{ij})}.
\label{eq:multi_objective_final}
\end{align}
These expressions also apply when one or more servers are unused.
\end{lemma}

A randomly arriving query is of task type $i$ and is routed to server $j$ with
probability $x_{ij}$. Thus,
summing $x_{ij}p_{ij}(\ell_{ij})$ over all task--server pairs gives
$(\ref{eq:multi_acc})$. Next, the contribution of an active server $j$ to the
mean system time over all arrivals is
\begin{align}\label{eq:server_delay_contribution}
s_j\mathbb{E}[T_j] &= \bar{m}_j
+\frac{\lambda}{2}\frac{s_j\bar{u}_j}{1-\lambda\bar{m}_j},
\qquad s_j>0.
\end{align}
An unused server contributes zero. Thus, summing
$(\ref{eq:server_delay_contribution})$ over the servers gives
$(\ref{eq:multi_delay})$. Substituting $(\ref{eq:multi_acc})$ and
$(\ref{eq:multi_delay})$ into $(\ref{eq:multi_utility_general})$ gives
$(\ref{eq:multi_objective_final})$.
\vspace{-0.12cm}
\subsection{Joint Problem Formulation}
\label{sec:joint_problem}

Our aim is to select the routing fractions
$\mathbf{x}\triangleq\{x_{ij}:i=1,\dots,N,\ j=1,\dots,M\}$ and the
reasoning-token budgets
$\boldsymbol{\ell}\triangleq\{\ell_{ij}:i=1,\dots,N,\ j=1,\dots,M\}$
that maximize the utility in $(\ref{eq:multi_objective_final})$. Directly
optimizing the integer budgets in $(\ref{eq:multi_integer_tokens})$ gives a
mixed-integer nonlinear problem. We first consider the continuous relaxation
$0\leq\ell_{ij}\leq\ell_{\max}$.

In addition to physical stability, we impose a stability margin
$\delta\in(0,1)$. The relaxed joint routing and token-allocation problem is
\begin{align}\label{eq:multi_joint_problem}
\max_{\{x_{ij},\ell_{ij}\}}\quad
& J(\mathbf{x},\boldsymbol{\ell}) \nonumber\\
\mbox{s.t.}\quad
& \sum_{j=1}^{M}x_{ij}=\pi_i,\qquad i=1,\dots,N, \nonumber\\
& x_{ij}\geq 0,\qquad i=1,\dots,N,\quad j=1,\dots,M, \nonumber\\
& 0\leq\ell_{ij}\leq\ell_{\max},
\qquad i=1,\dots,N,\quad j=1,\dots,M, \nonumber\\
& \lambda\bar{m}_j\leq 1-\delta,\qquad j=1,\dots,M.
\end{align}
The last constraint is stronger than physical stability and provides
queueing headroom at each server. Equivalently, we write the denominator of
the queueing term for server $j$ as
\begin{align}\nonumber\\[-20pt]\label{eq:routing_stability_margin}
d_j(\mathbf{x};\boldsymbol{\ell}) &\triangleq 1-\lambda
\sum_{i=1}^{N}x_{ij}t_{ij}(\ell_{ij})\geq\delta.
\end{align}
Thus, every queueing denominator is uniformly positive, and an unused server
satisfies this constraint automatically.

We assume that the feasible set in $(\ref{eq:multi_joint_problem})$ is
nonempty. Since $t_{ij}(\ell_{ij})\geq t_{0,ij}$, this assumption holds if and
only if there exist routing fractions satisfying
$(\ref{eq:xij_constraints})$ and the zero-budget feasibility condition, which
we write as
\begin{align}\label{eq:zero_token_feasibility}
\lambda\sum_{i=1}^{N}x_{ij}t_{0,ij} &\leq 1-\delta,
\qquad j=1,\dots,M.
\end{align}
Indeed, any feasible token allocation implies
$(\ref{eq:zero_token_feasibility})$, while setting all token budgets to zero
establishes the reverse implication. Under this assumption, the feasible set
is compact and the utility is continuous over this set. Thus,
$(\ref{eq:multi_joint_problem})$ has an optimal solution.

The problem in $(\ref{eq:multi_joint_problem})$ is generally nonconvex. The
products of the routing fractions and token budgets enter the stability
constraints, and the queueing terms introduce fractional coupling. However,
for fixed token budgets, the problem contains only the routing variables. For
fixed routing fractions, the token-allocation problem separates across the
servers.

After solving the continuous relaxation, we obtain implementable integer
budgets. Componentwise flooring preserves every stability constraint because
the service times increase with the token budgets. An upward rounding step
must be checked against all stability constraints.

\subsection{Single-Server Specialization and Problem Formulation}
\label{sec:single_server_specialization}

Setting $M=1$ specializes the system illustrated in
Fig.~\ref{fig:system_model}. In this case, $v_{i1}=1$,
$x_{i1}=\pi_i$, and $s_1=1$. To match the notation in the single-server
analysis, we replace the task index $i$ by $k$ and suppress the server index. Accordingly, we define
\begin{align}\label{eq:single_server_notation}
\ell_k &\triangleq \ell_{k1},\qquad
t_{0k}\triangleq t_{0,k1},\qquad c_k\triangleq c_{k1}, \nonumber\\
A_k &\triangleq A_{k1},\qquad b_k\triangleq b_{k1},\qquad
D_k\triangleq D_{k1}.
\end{align}
Thus, we write the service time and response accuracy of a type-$k$ query as
\begin{align}
t_k(\ell_k) &= t_{0k}+c_k\ell_k,
\label{eqn:reasoning_time}\\
p_k(\ell_k) &= A_k\left(1-e^{-b_k\ell_k}\right)+D_k.
\label{eq:single_accuracy}
\end{align}
The service-time random variable $S$ equals $t_k(\ell_k)$ with probability $\pi_k$, so
\begin{align}\label{eqn:service:first_moment}
\mathbb{E}[S] = \sum_{k=1}^{N}\pi_k t_k(\ell_k), \qquad 
\mathbb{E}[S^2] = \sum_{k=1}^{N}\pi_k t_k^2(\ell_k).
\end{align}
The corresponding single-server utility follows from
$(\ref{eq:multi_objective_final})$ as
\begin{align}\label{eq:objective}
J(\boldsymbol{\ell}) &= \alpha\sum_{k=1}^{N}\pi_kp_k(\ell_k)
-\frac{\lambda\mathbb{E}[S^2]}
{2\left(1-\lambda\mathbb{E}[S]\right)}-\mathbb{E}[S].
\end{align}

We write the implementable single-server budgets as
\begin{align}\label{eq:integer_tokens}
\ell_k &\in\{0,1,\dots,\ell_{\max}\},\qquad k=1,\dots,N.
\end{align}
We first optimize over continuous budgets and then obtain integer budgets as
described in Subsection~\ref{sec:integer_impl}. For the single-server analysis,
we impose the physical stability condition rather than the fixed stability
margin in $(\ref{eq:multi_joint_problem})$. We write the assumption that the
zero-token allocation is stable as $\lambda\sum_{k=1}^{N}\pi_k t_{0k} < 1.$
Since each service time increases with its token budget, the single-server
system has no feasible allocation if this condition does not hold.

In the single-server problem, we select a token budget for each task type to
maximize $(\ref{eq:objective})$ subject to the architectural limits and physical
stability. The relaxed problem is
\begin{align}\label{eq:opt_problem}
\max_{\{\ell_k\}_{k=1}^{N}}\quad
& J(\boldsymbol{\ell}) \nonumber\\
\mbox{s.t.}\quad
& 0\leq\ell_k\leq\ell_{\max},\qquad k=1,\dots,N, \nonumber\\
& \lambda\mathbb{E}[S]<1.
\end{align}
We solve $(\ref{eq:opt_problem})$ in Section~\ref{sec:optimal_allocation}. In
Section~\ref{sec:multi_server}, we develop the routing and token-allocation
updates for the joint problem \!$(\ref{eq:multi_joint_problem})$.\!

\section{Optimal Token Allocation for a Single Server}
\label{sec:optimal_allocation}

This section recalls the single-server results of our
conference paper~\cite{ozbas2026isit}: strict concavity,
the fixed-point characterization with its contraction
condition, the projected-gradient step-size bound,
and integer rounding. Section~\ref{sec:multi_server} reuses Lemmas~\ref{lem:concavity} and~\ref{lem:lipschitz_bound} for the server-wise problems~\eqref{eq:serverwise_token_update}.

We first show that the objective function in
\eqref{eq:opt_problem} is concave and the feasible set
is convex, which makes the overall optimization
problem convex, guaranteeing that any solution
satisfying the first-order optimality conditions
is globally optimal. We then write the associated
Lagrangian and state the KKT conditions that
characterize the optimal solution.
\vspace{-0.2cm}
\subsection{The Convexity of the Optimization Problem}

We first show that the objective $J(\bm{\ell})$ in~\eqref{eq:objective} is concave in
the vector of token budgets $\bm{\ell} = (\ell_1,\cdots,\ell_N)$.

\begin{lemma}
\label{lem:concavity}
On the set $\{\bm{\ell}\in[0,\ell_{\max}]^N : \lambda\,\mathbb{E}[S(\bm{\ell})] < 1\}$, the objective $J(\bm{\ell})$ is strictly concave.
\end{lemma}

\begin{IEEEproof}
The derivative of the expected waiting time for a query with respect to the reasoning-token budget $\ell_k$, that is $\frac{\partial \mathbb{E}[W]}{\partial \ell_k }$, is given by
\begin{align}\label{eqn:partial_der}
   \frac{\partial \mathbb{E}[W]}{\partial \ell_k } = \lambda \pi_k c_k \left(\frac{t_k(\ell_k)}{1-\lambda \mathbb{E}[S]} + \frac{\lambda \mathbb{E}[S^2]}{2(1-\lambda \mathbb{E}[S])^2}\right). 
\end{align}
Similarly, we find the second derivative of the expected waiting time for a query as
\begin{align}\label{eqn:partial_der2}
  \!  \frac{\partial^2 \mathbb{E}[W]}{\partial \ell_k \partial \ell_h } \!\!=\!\! \begin{cases} 
      \!\frac{\lambda \pi_k c_k^2 }{1\!-\!\lambda \mathbb{E}[S]}  \left(\!\frac{2\lambda \pi_k t_k(\ell_k)}{1\!-\!\lambda \mathbb{E}[S]} \!+\! \frac{\lambda^2 \pi_k \mathbb{E}[S^2]}{(1\!-\!\lambda \mathbb{E}[S])^2} \!+ \!1\!\right), \!\! & \!\!\text{if } k\!=\!h, \\
       \\
      \frac{\lambda^2\pi_k c_k\pi_h c_h}{(1\!-\!\lambda \mathbb{E}[S])^2}\left(t_k(\ell_k)\!+\!t_h(\ell_h)\!+\!\frac{\lambda\mathbb{E}[S^2] }{1\!-\!\lambda \mathbb{E}[S]}\right),
      & \!\!\text{if } k\!\neq\! h. 
   \end{cases}
\end{align}
Then, we form the Hessian matrix $\bm{H}\in\mathbb{R}^{N\times N}$ whose diagonal elements are $\frac{\partial^2 \mathbb{E}[W]}{\partial \ell_k^2}$ and whose off-diagonal elements are $\frac{\partial^2 \mathbb{E}[W]}{\partial \ell_k \partial \ell_h}$. To prove that $\mathbb{E}[W]$ is strictly convex with respect to the vector $\bm{\ell}$, it suffices to show that the Hessian matrix $\bm{H}$ is positive definite. In other words, we must have $\bm{z}^T\bm{H}\bm{z}>0$ for every nonzero vector $\bm{z}=[z_1,\dots,z_N]^T\in\mathbb{R}^N$. We find $\bm{z}^T \bm{H}\bm{z}$ as
\begin{align}\label{eqn:pos_def_1}
  \bm{z}^T \bm{H}\bm{z} = \frac{\lambda^3\mathbb{E}[S^2]}{\Delta^3} \Psi^2+\frac{2\lambda^2}{\Delta^2}\Phi\Psi+\frac{\lambda}{\Delta}\sum_{k=1}^{N}\pi_k c_k^2 z_k^2 , 
\end{align}
with $\Phi =\sum_{k=1}^{N} \pi_k c_k z_k t_k(\ell_k)$, $\Psi =\sum_{k=1}^{N} \pi_k c_k z_k$, and $\Delta = 1- \lambda \mathbb{E}[S]$.
After some algebraic manipulations, we can rewrite $ \bm{z}^T \bm{H}\bm{z}$ in (\ref{eqn:pos_def_1}) as
\begin{align}
    \frac{\lambda^3\mathbb{E}[S^2]}{\Delta^3}\! \left(\!\Psi\!+\!\frac{\Delta \Phi}{\lambda\mathbb{E}[S^2]}\right)^2\!\!\!+\! \frac{\lambda}{\Delta}\left(\!\sum_{k=1}^{N}\pi_k c_k^2 z_k^2\!-\!\frac{ \Phi^2}{\mathbb{E}[S^2]} \right). 
\end{align}
Since $\Delta>0$ on the stability region, the first term above is nonnegative, and
the second is nonnegative if and only if
\begin{align}\label{eqn:pos_cond}
    \!\!\left(\sum_{k=1}^{N} \pi_k c_k z_k t_k(\ell_k)\!\right)^2\!\!\!\leq \!\left(\sum_{k=1}^{N}\pi_k c_k^2 z_k^2\right)\!\left(\sum_{k=1}^{N}\pi_k t_k(\ell_k)^2\!\right)\!,\!\!
\end{align}
which holds due to the Cauchy–Schwarz inequality. Hence, $\bm{z}^T \bm{H}\bm{z}\geq 0$. To show that this inequality is strict, let $\bm{z}\neq\bm{0}$ and suppose that equality holds in (\ref{eqn:pos_cond}). Since $\pi_k>0$ and $t_k(\ell_k)\geq t_{0k}>0$ for all $k$, equality in the Cauchy–Schwarz inequality requires $c_k z_k=\kappa\, t_k(\ell_k)$ for all $k$ and some $\kappa\in\mathbb{R}$, where $\kappa\neq 0$ since $\bm{z}\neq\bm{0}$ and $c_k>0$. In that case, $\Psi=\kappa\,\mathbb{E}[S]$ and $\Phi=\kappa\,\mathbb{E}[S^2]$, so that
\begin{align*}
\Psi+\frac{\Delta \Phi}{\lambda\mathbb{E}[S^2]}
=\kappa\left(\mathbb{E}[S]+\frac{1-\lambda\mathbb{E}[S]}{\lambda}\right)
=\frac{\kappa}{\lambda}\neq 0,
\end{align*}
and the first term is strictly positive. As a result, we have $\bm{z}^T \bm{H}\bm{z}>0$ for every $\bm{z}\neq\bm{0}$, which implies that the Hessian matrix $\bm{H}$ is positive definite. Therefore, $\mathbb{E}[W]$ is strictly convex with respect to the vector $\bm{\ell}$. Equivalently, $-\mathbb{E}[W]$ is a strictly concave function with respect to $\bm{\ell}$. For the accuracy term $p_k(\ell_k)$ in (\ref{eq:objective}), we have
\begin{align}
   \!\! \!\!\frac{\partial p_k(\ell_k) }{\partial \ell_k} \!\!=\!\! A_k b_k e^{-b_k\ell_k}\!>\!0, ~ \frac{\partial^2 p_k(\ell_k) }{\partial \ell_k^2}\! \!=\!\! -A_k b_k^2 e^{-b_k\ell_k}\!<\!0.\!\!
\end{align}
Thus, the accuracy term  $p_k(\ell_k)$ is an increasing concave function of $\ell_k$. As a result, the term $\alpha \sum_{k=1}^N \pi_k\, p_k(\ell_k)$ in $J(\bm{\ell})$ becomes concave. Since the mean service time $\mathbb{E}[S(\bm{\ell})]$ is affine in $\bm{\ell}$, the objective function $\!J(\bm{\ell})\!$ is strictly concave.
\end{IEEEproof}

By Lemma~\ref{lem:concavity}, $J(\bm{\ell})$ is strictly concave on the
feasible set of \eqref{eq:opt_problem}, which is convex as the intersection of
the box $[0,\ell_{\max}]^N$ and the open half-space
$\lambda\mathbb{E}[S(\bm{\ell})]<1$. Hence, \eqref{eq:opt_problem}, or
equivalently the minimization of $-J(\bm{\ell})$ over the same set, is a convex
problem. An optimizer exists under the zero-token stability assumption, which
makes $\mathbf{0}$ feasible with a finite utility. As
$\lambda\mathbb{E}[S(\bm{\ell})]\to1$, the waiting-time term diverges, because
$\mathbb{E}[S^2]\geq\mathbb{E}[S]^2$ keeps its numerator bounded away from zero
while its denominator vanishes, whereas the accuracy term is bounded by
$\alpha$. Hence, $J(\bm{\ell})\to-\infty$ at the stability boundary. The
superlevel set $\{\bm{\ell}\in[0,\ell_{\max}]^N:
\lambda\mathbb{E}[S(\bm{\ell})]<1,\ J(\bm{\ell})\geq J(\mathbf{0})\}$, which
contains every maximizer, therefore stays away from this boundary, so it is
closed as well as bounded, and hence compact. The continuous function $J$ attains its maximum on this set, which is also its maximum over the feasible set. Strict concavity makes the optimizer unique.

\subsection{Fixed-Point Iteration via Lagrangian Formulation}
By the existence argument above, the optimizer lies in the open stability
region, so the stability constraint is inactive at the optimum. Since the
first-order optimality conditions are local, only the box constraints $0\le\ell_k\le\ell_{\max}$ enter
them, and we define the Lagrangian \cite{boyd2004convex} of the equivalent
minimization of $-J(\bm{\ell})$ with these constraints as
\begin{align}
\mathcal{L}(\boldsymbol{\ell}, \boldsymbol{\mu}, \boldsymbol{\nu})
&=
-J(\boldsymbol{\ell})
- \sum_{k=1}^{N} \mu_k \ell_k
+ \sum_{k=1}^{N} \nu_k (\ell_k - \ell_{\max}),
\end{align}
where $\mu_k\ge 0$ and $\nu_k\ge 0$ are the Lagrange multipliers. Since $J$ is
concave, the following KKT conditions are necessary and sufficient for a point
in the stability region to be optimal:
\begin{align}
\frac{\partial \mathcal{L}}{\partial \ell_k} =&
\lambda \pi_k c_k \left(\frac{t_k(\ell_k)}{1-\lambda \mathbb{E}[S]} + \frac{\lambda \mathbb{E}[S^2]}{2(1-\lambda \mathbb{E}[S])^2}\right) +\pi_k c_k \nonumber \\
& -\alpha \pi_k A_k b_k e^{-b_k \ell_k}
- \mu_k + \nu_k
= 0 ,
\label{eq:kkt_stationarity_final}
\end{align}
together with the complementary slackness (C.S.) conditions
\begin{equation}
\mu_k \ell_k = 0,
\quad
\nu_k(\ell_k - \ell_{\max}) = 0,
\label{eq:slackness_final}
\end{equation}
for all $k =1,\cdots, N$. Similarly, by C.S. conditions,
either $\mu_k = 0$ with $\ell_k \ge 0$, or $\ell_k = 0$ with $\mu_k \ge 0$. Moreover,
from $\nu_k(\ell_k - \ell_{\max}) = 0$, it follows that either $\nu_k = 0$ and
$\ell_k \le \ell_{\max}$, or $\nu_k > 0$ and $\ell_k = \ell_{\max}$. For an interior component $0<\ell_k<\ell_{\max}$, complementary slackness gives $\mu_k=\nu_k=0$. We define $L_k(\boldsymbol\ell)>0$ and $K_k(\boldsymbol\ell)$ so that this interior stationarity condition becomes
\begin{align}
\ell_k - L_k(\boldsymbol{\ell})\, e^{-b_k \ell_k} = K_k(\boldsymbol{\ell}),
\label{eq:LK_simple}
\end{align}
where $L_k(\boldsymbol{\ell})$ and $K_k(\boldsymbol{\ell})$ depend on
$\boldsymbol{\ell}$ through the aggregate moments
$\mathbb{E}[S(\boldsymbol{\ell})]$ and $\mathbb{E}[S^2(\boldsymbol{\ell})]$ and are given by 
\begin{align}
L_k(\boldsymbol{\ell})
&\triangleq
\frac{\alpha A_k b_k}{\lambda c_k^2}
\bigl(1-\lambda\mathbb{E}[S(\boldsymbol{\ell})]\bigr),
\\
K_k(\boldsymbol{\ell})
&\triangleq
-\frac{t_{0k}}{c_k}
-\frac{1\!-\!\lambda\mathbb{E}[S(\boldsymbol{\ell})]}{\lambda c_k}
-\frac{\lambda\,\mathbb{E}[S^2(\boldsymbol{\ell})]}
{2c_k\bigl(1\!-\!\lambda\mathbb{E}[S(\boldsymbol{\ell})]\bigr)}.
\end{align}

We note that $L_k(\boldsymbol{\ell})$ and $K_k(\boldsymbol{\ell})$ depend on
$\ell_h$ for $h = 1,\cdots,N$. This coupling induces a \textit{general fixed-point
mapping} implied by the KKT system. Solving \eqref{eq:LK_simple} for $\ell_k$ yields a closed-form update in terms of
the Lambert-$W$ function \cite{corless1996lambertw}:
\begin{equation}
\widehat{\ell}_k(\boldsymbol{\ell})
=
\frac{1}{b_k}\,
W\!\left(
b_k L_k(\boldsymbol{\ell})\, e^{-b_k K_k(\boldsymbol{\ell})}
\right)
+
K_k(\boldsymbol{\ell}),
\label{eq:LK_lambert_fp}
\end{equation}
where $W(\cdot)$ denotes the principal branch of the Lambert-$W$ function, unrelated to waiting times $W$ and $W_j$.

Equation~\eqref{eq:LK_simple} characterizes only the components that lie
strictly inside $[0,\ell_{\max}]$. To include the boundary components, we fix $\boldsymbol{\ell}$ in the stability region and define the scalar function
\begin{equation}
F_k(y;\boldsymbol{\ell})\triangleq y-L_k(\boldsymbol{\ell})e^{-b_ky}
-K_k(\boldsymbol{\ell}),\qquad y\in\mathbb{R},
\label{eq:Fk_def}
\end{equation}
in which the aggregate moments, and hence $L_k(\boldsymbol{\ell})$ and
$K_k(\boldsymbol{\ell})$, are held at their values at $\boldsymbol{\ell}$ while
$y$ varies. Since $\partial F_k(y;\boldsymbol{\ell})/\partial y
=1+b_kL_k(\boldsymbol{\ell})e^{-b_ky}>0$, the function $F_k(\cdot;\boldsymbol{\ell})$
is strictly increasing, and since it tends to $-\infty$ as $y\to-\infty$ and to
$+\infty$ as $y\to+\infty$, its unique root is $\widehat{\ell}_k(\boldsymbol{\ell})$
in \eqref{eq:LK_lambert_fp}. Moreover, evaluating $F_k$ at $y=\ell_k$ recovers
the partial derivative of $-J$ up to a positive factor:
\begin{equation}
\frac{\partial(-J)}{\partial\ell_k}
=\frac{\lambda\pi_kc_k^2}{1-\lambda\mathbb{E}[S(\boldsymbol{\ell})]}\,
F_k(\ell_k;\boldsymbol{\ell}).
\label{eq:grad_Fk}
\end{equation}
The stationarity condition
\eqref{eq:kkt_stationarity_final} states that this derivative equals
$\mu_k-\nu_k$. Together with the complementary slackness conditions in
\eqref{eq:slackness_final}, the KKT conditions for component $k$ therefore
reduce to $F_k(0;\boldsymbol{\ell})\geq0$ if $\ell_k=0$,
$F_k(\ell_{\max};\boldsymbol{\ell})\leq0$ if $\ell_k=\ell_{\max}$, and
$F_k(\ell_k;\boldsymbol{\ell})=0$ if $0<\ell_k<\ell_{\max}$. Since
$F_k(\cdot;\boldsymbol{\ell})$ is strictly increasing with root
$\widehat{\ell}_k(\boldsymbol{\ell})$, the first case is equivalent to
$\widehat{\ell}_k(\boldsymbol{\ell})\leq0$, the second to
$\widehat{\ell}_k(\boldsymbol{\ell})\geq\ell_{\max}$, and the third to
$\ell_k=\widehat{\ell}_k(\boldsymbol{\ell})$. Hence, $\boldsymbol{\ell}$
satisfies the KKT conditions if and only if each $\ell_k$ equals
$\widehat{\ell}_k(\boldsymbol{\ell})$ clipped to $[0,\ell_{\max}]$. Since
\eqref{eq:opt_problem} is convex and $J$ is strictly concave, its optimal
solution $\boldsymbol{\ell}^\star$ is therefore the unique vector in the
stability region that satisfies
\begin{equation}
\ell_k^\star
=
\min\!\Bigl\{
\max\!\bigl(\widehat{\ell}_k(\boldsymbol{\ell}^\star),\,0\bigr),
\ \ell_{\max}
\Bigr\},
\quad k=1,\cdots,N.
\label{eq:projected_fp_final_LK}
\end{equation}

\noindent\textbf{Fixed-point algorithm.}
Equation~\eqref{eq:projected_fp_final_LK} suggests the iterative update given by
\begin{equation}
\!\!\ell_k^{(n+1)}
\!\!=\!
\min\!\Bigl\{
\max\!\bigl(\widehat{\ell}_k(\boldsymbol{\ell}^{(n)}),\,0\bigr),
\ \ell_{\max}
\Bigr\},\!\!
\quad k=1,\cdots,N.\!
\label{eq:proj_fp_iteration_LK}
\end{equation}
Under a contraction condition on the Jacobian of
$\widehat{\boldsymbol{\ell}}(\cdot)$ (which will be discussed in the next subsection),
this projected fixed-point method converges to the unique KKT point
$\boldsymbol{\ell}^\star$.

\subsection{Sufficient Condition for Convergence}
\label{sec:convergence_fp}

Recall the unconstrained fixed-point map
$\widehat{\boldsymbol{\ell}}(\boldsymbol{\ell})$ defined componentwise in
\eqref{eq:LK_lambert_fp} and the projected iteration defined in
\eqref{eq:proj_fp_iteration_LK}. Since the projection onto
$[0,\ell_{\max}]^N$ is nonexpansive, it suffices to establish that the
unprojected mapping $\widehat{\boldsymbol{\ell}}(\cdot)$ is a contraction on
$[0,\ell_{\max}]^N$. For that, we derive an explicit Lipschitz constant based on the Jacobian of $\widehat{\boldsymbol{\ell}}(\cdot)$.

\begin{lemma}
\label{lem:contraction_bound_LW}
We define $t_k^{\max}\triangleq t_{0k}+c_k\ell_{\max}$ for $k=1,\dots,N$,
$t_{\max}\triangleq\max_{1\leq k\leq N} t_k^{\max}$,
$t_{\min}\triangleq\min_{1\leq k\leq N} t_{0k}$,
$\mathbb{E}[S]_{\max}\triangleq\sum_{k=1}^N\pi_k t_k^{\max}$, and
$\mathbb{E}[S^2]_{\max}\triangleq\sum_{k=1}^N\pi_k (t_k^{\max})^2$ and assume that
$\rho_{\max}\triangleq \lambda\mathbb{E}[S]_{\max}<1$. Let
\begin{align*}
G_{\max}\triangleq
\frac{\lambda\, t_{\max}}{1-\rho_{\max}}
+
\frac{\lambda^2\,\mathbb{E}[S^2]_{\max}}{2(1-\rho_{\max})^2},
\\
\quad
\Gamma\triangleq\max\left\{1-\lambda t_{\min},\,G_{\max}-1\right\}.
\end{align*}
Then, for all
$\boldsymbol{\ell}\!\in\![0,\ell_{\max}]^N$ and all $k,h\!\in\!\{1,\dots,N\}$, we have
\begin{align}
\left|\!
\frac{\partial \widehat{\ell}_k(\boldsymbol{\ell})}{\partial \ell_h}
\!\right|
\!\le\!
\frac{\pi_h c_h}{c_k}\,\Gamma
\!+\!
\frac{\lambda\,\pi_h c_h}{b_k(1\!-\!\rho_{\max})}.
\label{eq:LW_partial_bound_compact}
\end{align}

Hence, the Jacobian matrix
$\mathcal{J}_{\widehat{\boldsymbol{\ell}}}(\boldsymbol{\ell})
\in\mathbb{R}^{N\times N}$
of $\widehat{\boldsymbol{\ell}}(\cdot)$ at
$\boldsymbol{\ell}$, whose $(k,h)$ entry is
$\partial\widehat{\ell}_k(\boldsymbol{\ell})/
\partial\ell_h$, satisfies
\begin{align}\label{eq:L_infty_LW_compact}
\bigl\|\mathcal{J}_{\widehat{\boldsymbol{\ell}}}
(\boldsymbol{\ell})\bigr\|_\infty
\!\le\!
L_\infty
\!\triangleq\!
\max_k\!\left\{\!
\frac{\Gamma}{c_k}
+
\frac{\lambda}{b_k(1\!-\!\rho_{\max})}
\!\right\}
\sum_{h=1}^N\!\pi_h c_h .\!
\end{align}
In particular, if $L_\infty<1$, then $\widehat{\boldsymbol{\ell}}$ is a contraction on $[0,\ell_{\max}]^N$ in the $\ell_\infty$-norm.
\end{lemma}

\begin{IEEEproof}
By applying the chain rule to \eqref{eq:LK_lambert_fp}, we obtain
\begin{align}
\frac{\partial \widehat{\ell}_k}{\partial \ell_h}
=
\frac{1}{b_k}W'(z_k(\boldsymbol{\ell}))\,\frac{\partial z_k(\boldsymbol{\ell})}{\partial \ell_h}
+\frac{\partial K_k(\boldsymbol{\ell})}{\partial \ell_h},
\label{eq:LW_chain_rule_short}
\end{align}
where $z_k(\boldsymbol{\ell})\!\triangleq\! b_kL_k(\boldsymbol{\ell})e^{-b_kK_k(\boldsymbol{\ell})}>0$.
For $z>0$, $W'(z)=\frac{W(z)}{z(1+W(z))}$. Moreover,
\[
\frac{\partial z_k}{\partial \ell_h}
=
z_k\!\left(\!
\frac{1}{L_k}\frac{\partial L_k}{\partial \ell_h}
-b_k\frac{\partial K_k}{\partial \ell_h}
\!\right)\!.
\]
Defining $\omega_k\triangleq W(z_k)/(1+W(z_k))\in(0,1)$ yields $\frac{\partial \widehat{\ell}_k}{\partial \ell_h} \!=\!
\frac{\omega_k}{b_kL_k}\frac{\partial L_k}{\partial \ell_h}
\!+\!(1\!-\!\omega_k)\frac{\partial K_k}{\partial \ell_h},$ which gives
\begin{align}
\left|\frac{\partial \widehat{\ell}_k}{\partial \ell_h}\right| \!\le\!
\frac{1}{b_kL_k}\left|\frac{\partial L_k}{\partial \ell_h}\right|
\!+\!\left|\frac{\partial K_k}{\partial \ell_h}\right|\!.\!\!
\label{eq:LW_basic_bound_short}
\end{align}
From the definitions of $L_k(\boldsymbol{\ell})$ and $K_k(\boldsymbol{\ell})$, we have
\begin{align*}
\frac{1}{b_kL_k}
\frac{\partial L_k}{\partial \ell_h}
=
-\frac{\lambda\,\pi_h c_h}{b_k(1\!-\!\lambda\mathbb{E}[S])}, \quad
\frac{\partial K_k}{\partial \ell_h}
=
\frac{\pi_h c_h}{c_k}\bigl(1-G_h(\boldsymbol{\ell})\bigr),
\end{align*}
where $G_h(\boldsymbol{\ell})\triangleq\frac{\lambda t_h(\ell_h)}{1-\lambda\mathbb{E}[S]}+\frac{\lambda^2\mathbb{E}[S^2]}{2(1-\lambda\mathbb{E}[S])^2}$.
Using the bounds $t_{\min}\le t_h(\ell_h)\le t_{\max}$,
$\mathbb{E}[S^2(\boldsymbol{\ell})]\le \mathbb{E}[S^2]_{\max}$, and
$1-\rho_{\max}\le 1-\lambda\mathbb{E}[S(\boldsymbol{\ell})]\le 1$, we obtain
$\lambda t_{\min}\le G_h(\boldsymbol{\ell})\le G_{\max}$, and hence
$|1-G_h(\boldsymbol{\ell})|\le\Gamma$. Therefore,
\begin{align*}
\frac{1}{b_kL_k}\!\left|\!
\frac{\partial L_k}{\partial \ell_h}
\!\right|
\!\le\!
\frac{\lambda\,\pi_h c_h}{b_k(1\!-\!\rho_{\max})}, \qquad
\left|\!
\frac{\partial K_k}{\partial \ell_h}
\!\right|
\!\le\!
\frac{\pi_h c_h}{c_k}\,\Gamma.
\end{align*}
Substituting these bounds into \eqref{eq:LW_basic_bound_short} proves
\eqref{eq:LW_partial_bound_compact}. Summing over $h$ and taking the maximum
over $k$ yields \eqref{eq:L_infty_LW_compact}, and  $L_\infty\!<\!1$ ensures
contraction by the Banach fixed-point theorem \cite{Banach1922}.\!\!\!
\end{IEEEproof}

The condition $L_\infty<1$ is restrictive. Let
$k_\star\in\arg\min_k c_k$ and $\bar c=\sum_h\pi_hc_h$.
Since $\bar c\ge c_{k_\star}$ and
$\Gamma\ge1-\lambda t_{\min}>0$,
\eqref{eq:L_infty_LW_compact} implies
\begin{equation*}
L_\infty<1\;\Longrightarrow\;
\frac{1}{b_{k_\star}}
<\frac{t_{\min}(1-\rho_{\max})}{\bar c}.
\end{equation*}
Thus, accuracy must saturate within fewer tokens than the
shortest prefill time in mean per-token units. For the three
models in Table~\ref{tab:multi_fit}, $t_{\min}/\bar c$
is $1.4$, $11.7$, and $12.7$ tokens, below their respective
$1/b_{k_\star}$ scales of $6.0$, $330$, and $25.4$ tokens
(GSM8K chosen for OLMo's tied minimum). Hence, this
sufficient condition fails for all three profiles, although
fixed-point convergence may still occur, as in
Subsection~\ref{sec:single_server_results}.

\subsection{Gradient Ascent Algorithm}
\label{sec:gd_method}

The projected fixed-point method provided in Subsection~\ref{sec:convergence_fp}
requires that the mapping is contractive. When this condition does not hold,
the iteration may not converge. To obtain a convergence guarantee without a fixed-point contraction assumption, we use
projected gradient ascent (PGA) on a compact feasible region with a positive stability margin.
The method requires a Lipschitz bound for the gradient on that region. Remark~\ref{rem:box} specifies
when a stable working box or the margin-constrained projection recovers the original single-server optimizer. The PGA iterations are given as
\begin{equation}
\boldsymbol{\ell}^{(n+1)}
=
\mathcal{P}_{[0,\ell_{\max}]^N}
\!\left(
\boldsymbol{\ell}^{(n)} + \eta \nabla J(\boldsymbol{\ell}^{(n)})
\right),
\label{eq:gd_update_v2}
\end{equation}
where $\eta>0$ is the learning rate. Here, $\mathcal{P}_{[0,\ell_{\max}]^N}(\cdot)$ denotes the projection operator onto the feasible set $[0,\ell_{\max}]^N$ applied when the gradient ascent update exceeds this set. Since $J(\bm{\ell})$ is strictly concave on the stability region (due to Lemma~\ref{lem:concavity}), choosing $\eta$ small enough guarantees
convergence to the unique optimum $\boldsymbol{\ell}^\star$ \cite{bertsekas1999nonlinear}. Specifically, suppose that the gradient of $J(\bm{\ell})$ is Lipschitz continuous with respect to the Euclidean norm, i.e., there exists $L_J>0$ such that
\begin{align*}
\|\nabla J(\boldsymbol{x}) - \nabla J(\boldsymbol{y})\|_{2}
\le
L_{J} \,\|\boldsymbol{x}-\boldsymbol{y}\|_{2},
\quad \forall \boldsymbol{x},\boldsymbol{y}\in[0,\ell_{\max}]^N.
\end{align*}
Since $[0,\ell_{\max}]^N$ is convex, this holds whenever $\|\nabla^2 J(\boldsymbol{\ell})\|_{2} \leq L_{J}$ for all $\boldsymbol{\ell}\in[0,\ell_{\max}]^N$. Moreover, since the Hessian $\nabla^2 J(\boldsymbol{\ell})$ is symmetric, its spectral norm equals its largest eigenvalue in magnitude, which is bounded by any induced matrix norm; in particular, $\|\nabla^2 J(\boldsymbol{\ell})\|_{2}\le\|\nabla^2 J(\boldsymbol{\ell})\|_{\infty}$. Hence, it suffices to find a constant $L_J$ such that $\|\nabla^2 J(\boldsymbol{\ell})\|_{\infty}\le L_J$ for all $\boldsymbol{\ell}\in[0,\ell_{\max}]^N$. Then, by \cite[Prop. 2.3.2]{bertsekas1999nonlinear}, every limit point of the iterates of (\ref{eq:gd_update_v2}) is stationary, and since the iterates stay in a compact set on which $J$ is strictly concave and therefore has a unique stationary point, the whole sequence converges to $\boldsymbol{\ell}^\star$ whenever we have
\begin{align}
0 < \eta < \frac{2}{L_{J}}.
\label{eq:stepsize_rule_v2}
\end{align}
To establish such a constant, we bound the $\ell_\infty$-norm of the Hessian of $J(\bm{\ell})$ over the box, i.e., $\max_{\boldsymbol{\ell}\in[0,\ell_{\max}]^N}
\bigl\|\nabla^2 J(\boldsymbol{\ell})\bigr\|_{\infty}.$ Under the box-stability condition $\rho_{\max}<1$ (see Remark~\ref{rem:box}), the box
$[0,\ell_{\max}]^N$ is compact and lies entirely within the stability region
$\lambda\mathbb{E}[S(\boldsymbol{\ell})] < 1$. Hence, we can compute a uniform bound by evaluating the worst-case values over this box.

\begin{lemma}
\label{lem:lipschitz_bound}
Let $J(\boldsymbol{\ell})$ be the objective function in~\eqref{eq:objective}. Let us recall the service-time model in Subsection~\ref{sec:single_server_specialization} and also the definitions of $t_k^{\max}$ for $k\in\{1,\cdots,N\}$, $\mathbb{E}[S]_{\max}$, $\mathbb{E}[S^2]_{\max}$, and $\rho_{\max} =  \lambda \mathbb{E}[S]_{\max} < 1$ from Lemma~\ref{lem:contraction_bound_LW}.
For $k,h\in\{1,\dots,N\}$, let us define
\begin{align}
H_{kh}
\triangleq& \frac{\lambda \mathbf{1}_{\{k=h\}}\pi_k c_k^2 }{1-\rho_{\max}} + \frac{\lambda^2 \pi_k c_k \pi_h c_h (t_k^{\max}+ t_h^{\max})}{(1-\rho_{\max})^2} \nonumber\\ &+ \frac{\lambda^3 \pi_k c_k \pi_h c_h \mathbb{E}[S^2]_{\max}}{(1-\rho_{\max})^3}+\alpha\mathbf{1}_{\{k=h\}}\pi_k A_k b_k^2 ,
\end{align}
where $\mathbf{1}_{\{k=h\}}$ is the indicator function, which is equal to one when $k=h$, and zero otherwise. Then, for every feasible
$\boldsymbol{\ell}\!\in\![0,\ell_{\max}]^N$ satisfying
$\!\lambda \mathbb{E}[S(\boldsymbol{\ell})]\! <\! 1$, we have
\[
\left|
\frac{\partial^2 J(\boldsymbol{\ell})}{\partial \ell_k \partial \ell_h}
\right|
\le H_{kh},
\qquad \forall\,k,h,
\]
and consequently
\begin{equation}
\bigl\|\nabla^2 J(\boldsymbol{\ell})\bigr\|_\infty
\le
L_J
\triangleq
\max_{k}
\sum_{h=1}^N H_{kh},
~
\forall\,\boldsymbol{\ell}\in[0,\ell_{\max}]^N .
\label{eq:HJ_bound_lemma}
\end{equation}
In particular, since $\nabla^2 J(\boldsymbol{\ell})$ is symmetric, we also have
$\|\nabla^2 J(\boldsymbol{\ell})\|_2\le L_J$, and the gradient $\nabla J$ is
globally Lipschitz continuous on $[0,\ell_{\max}]^N$ with Lipschitz constant
$L_J$ in the Euclidean norm.
\end{lemma}

\begin{IEEEproof}
We decompose $J(\boldsymbol{\ell})$ into the system time and the accuracy terms, and bound the
second derivatives of each component. We denote the accuracy term in
(\ref{eq:objective}) by
\begin{align*}
P(\boldsymbol{\ell})\!
\triangleq\!
\alpha \sum_{k=1}^N \pi_k\, p_k(\ell_k)
\!=\!
\alpha \sum_{k=1}^N \pi_k \left(A_k \left(1 - e^{-b_k\ell_k}\right) +D_k\right).
\end{align*}
Since each summand of $P(\boldsymbol{\ell})$ depends on a single component of
$\boldsymbol{\ell}$, we find its second derivatives as
\begin{align}
  \!\!\frac{\partial^2 P(\boldsymbol{\ell})}{\partial \ell_k\partial \ell_h}  = \begin{cases} 
      \!\!- \alpha\ \!\pi_k A_k b_k^2 e^{-b_k \ell_k}, & \text{\!\!if } h\!=\!k,\!\! \\
      0, & \text{\!\!o.w.\!\!\!\!\!}
   \end{cases}
\end{align}
Then, we can obtain the upper bound for the second derivative of the accuracy term as  $\left|\frac{\partial^2 P(\boldsymbol{\ell})}{\partial \ell_k^2}\right|\leq \alpha \pi_k A_k b_k^2$. This yields the term
$\alpha\,\mathbf{1}_{\{k=h\}}\,\pi_k A_k b_k^2$ in $H_{kh}$.

The system time contribution to $J(\boldsymbol{\ell})$ depends on $\boldsymbol{\ell}$ only through
$\mathbb{E}[S(\boldsymbol{\ell})]$ and $\mathbb{E}[S^2(\boldsymbol{\ell})]$. Then, by recalling the mean system time $\mathbb{E}[T]=\frac{\lambda\, \mathbb{E}[S^2]}
     {2\left(1 - \lambda\, \mathbb{E}[S]\right)}
+ \mathbb{E}[S] $, we obtain the second derivative of the system time as 
\begin{align}
\frac{\partial^2 \mathbb{E}[T] }{\partial \ell_k \partial \ell_h}
 =& \frac{\lambda \mathbf{1}_{\{k=h\}}\pi_k c_k^2 }{1-\lambda \mathbb{E}[S(\boldsymbol{\ell})]} + \frac{\lambda^2 \pi_k c_k \pi_h c_h (t_k(\ell_k)+ t_h(\ell_h))}{(1-\lambda \mathbb{E}[S(\boldsymbol{\ell})])^2} \nonumber\\ &+ \frac{\lambda^3 \pi_k c_k \pi_h c_h \mathbb{E}[S^2(\boldsymbol{\ell})]}{(1-\lambda \mathbb{E}[S(\boldsymbol{\ell})])^3}.   
\end{align}
Then, by using the bounds $t_k(\ell_k) \le t_k^{\max}$ and $t_h(\ell_h) \le t_h^{\max}$, $\mathbb{E}[S(\boldsymbol{\ell})]\le\mathbb{E}[S]_{\max}$, and $\mathbb{E}[S^2(\boldsymbol{\ell})]\le\mathbb{E}[S^2]_{\max}$, and $\lambda\mathbb{E}[S(\boldsymbol{\ell})]\le \rho_{\max}<1$, we obtain
\begin{align}
\left|\frac{\partial^2 \mathbb{E}[T] }{\partial \ell_k \partial \ell_h}\right|
 \leq & \frac{\lambda \mathbf{1}_{\{k=h\}}\pi_k c_k^2 }{1-\rho_{\max}} + \frac{\lambda^2 \pi_k c_k \pi_h c_h (t_k^{\max}+ t_h^{\max})}{(1-\rho_{\max})^2} \nonumber\\ &+ \frac{\lambda^3 \pi_k c_k \pi_h c_h \mathbb{E}[S^2]_{\max}}{(1-\rho_{\max})^3},   
\end{align}
which corresponds to the system time part of $H_{kh}$.

Adding the system time and accuracy contributions yields $\left|
\frac{\partial^2 J(\boldsymbol{\ell})}{\partial \ell_k \partial \ell_h}
\right|
\le H_{kh},$ for all $k$, $h$ and for all feasible $\boldsymbol{\ell}$. Therefore, we have
\begin{align}
\!\!\bigl\|\nabla^2 J(\boldsymbol{\ell})\bigr\|_{\infty}
\!\!=\!
\max_k \sum_{h=1}^N
\left|
\frac{\partial^2 J(\boldsymbol{\ell})}{\partial \ell_k \partial \ell_h}
\right|\!\le\!
L_J
\!=\!
\max_k \sum_{h=1}^N H_{kh},
\end{align}
which establishes~\eqref{eq:HJ_bound_lemma}. Finally, since
$\nabla^2 J(\boldsymbol{\ell})$ is symmetric,
$\|\nabla^2 J(\boldsymbol{\ell})\|_2\le\|\nabla^2 J(\boldsymbol{\ell})\|_\infty\le L_J$,
which yields the global Lipschitz continuity of $\nabla J$ with constant $L_J$
in the Euclidean norm.
\end{IEEEproof}

Thus, Lemma~\ref{lem:lipschitz_bound} provides the Lipschitz constant
required for the convergence analysis. Substituting the bound
\(
\|\nabla^2 J(\boldsymbol{\ell})\|_2\le\|\nabla^2 J(\boldsymbol{\ell})\|_\infty \le L_J
\)
into the learning rate condition \eqref{eq:stepsize_rule_v2}, we obtain
\begin{equation}
 0 \;< \;\eta \;<\; \frac{2}{L_J} =\frac{2}{\max_{k} \sum_{h=1}^N H_{kh}} .
\label{eq:eta_final_v2}
\end{equation}

\noindent
Hence, the PGA update in \eqref{eq:gd_update_v2} converges to the unique optimum
$\boldsymbol{\ell}^\star$ for any initialization in the projection box,
independent of the contractivity properties of the fixed-point method, provided
that the projection box satisfies the box-stability condition
$\rho_{\max}\!<\!1$. We discuss this requirement next.

In the numerical implementation, we accelerate PGA
using adaptive Barzilai--Borwein step sizes and
monotone Armijo backtracking. Each trial update is
projected onto the stability-margin feasible set.
\begin{remark}
\label{rem:box}
Lemmas~\ref{lem:contraction_bound_LW} and~\ref{lem:lipschitz_bound} require the
box-stability condition $\rho_{\max}=\lambda\mathbb{E}[S]_{\max}<1$, i.e., the
entire projection box must lie within the stability region. When the
architectural limit $\ell_{\max}$ is large, this condition may fail for the box
$[0,\ell_{\max}]^N$. In that case, we carry out the iterations
\eqref{eq:proj_fp_iteration_LK} and \eqref{eq:gd_update_v2} over a restricted
working box $[0,\bar{\ell}]^N$, where $\bar{\ell}\le\ell_{\max}$ satisfies
\begin{align}
\bar{\ell}
\;<\;
\frac{1/\lambda-\sum_{k=1}^N\pi_k t_{0k}}{\sum_{k=1}^N \pi_k c_k}.
\label{eq:box_condition}
\end{align}
The right-hand side of \eqref{eq:box_condition} is positive under the
zero-token stability condition $\lambda\sum_{k=1}^N\pi_k t_{0k}<1$ in
Subsection~\ref{sec:single_server_specialization}. Moreover,
\eqref{eq:box_condition} is equivalent to $\rho_{\max}<1$ when $\ell_{\max}$ is
replaced by $\bar{\ell}$ in the definitions of
Lemma~\ref{lem:contraction_bound_LW}. Thus,
Lemmas~\ref{lem:contraction_bound_LW} and~\ref{lem:lipschitz_bound} hold over
the working box with the correspondingly modified constants, and every
projected iterate remains within the stability region. Since $L_\infty$ and
$L_J$ increase as $\rho_{\max}$ approaches one, choosing $\bar{\ell}$ close to
the bound in \eqref{eq:box_condition} makes the contraction condition harder
to satisfy and reduces the admissible step size in \eqref{eq:eta_final_v2}.

The working box causes no loss of optimality when it is inactive at the
solution. Let $\tilde{\boldsymbol{\ell}}$ denote the maximizer of
$J(\boldsymbol{\ell})$ over $[0,\bar{\ell}]^N$, which exists since the working
box is compact and is unique by Lemma~\ref{lem:concavity}. If
$\tilde{\ell}_k<\bar{\ell}$ for all $k$, then $\tilde{\boldsymbol{\ell}}$
satisfies the KKT conditions of \eqref{eq:opt_problem} with $\nu_k=0$ for all
$k$. Since \eqref{eq:opt_problem} is a convex problem, these
conditions are sufficient for global optimality, and we have
$\tilde{\boldsymbol{\ell}}=\boldsymbol{\ell}^\star$. If instead
$\tilde{\ell}_k=\bar{\ell}$ for some $k$, the working box may exclude
$\boldsymbol{\ell}^\star$, since \eqref{eq:box_condition} imposes the same
upper bound on every token budget.

The margin-constrained projection developed in
Section~\ref{sec:multi_fixed_routing_tokens} avoids this restriction, since it
constrains the mean service time instead of imposing a common bound below
$\ell_{\max}$ on every token budget. For the single-server problem, the
corresponding update with $M=1$ can replace the working box when
$\tilde{\ell}_k=\bar{\ell}$ for some $k$. By the argument above, the resulting
solution equals $\boldsymbol{\ell}^\star$ whenever it satisfies the margin
constraint strictly, which holds for every
$\delta<1-\lambda\mathbb{E}[S(\boldsymbol{\ell}^\star)]$. For the multi-server
problem, the token update must also preserve the stability margin $\delta$ in
\eqref{eq:multi_joint_problem}. Thus, we use this projection directly rather
than a working box for each server. Its projection set coincides with the
fixed-routing feasible region of \eqref{eq:multi_joint_problem}.
\end{remark}
 
\subsection{Integer Projection}
\label{sec:integer_impl}

We define the utilization associated with a token allocation
$\boldsymbol{\ell}$ as $\rho(\boldsymbol{\ell})
\triangleq
\lambda\sum_{k=1}^{N}\pi_k(t_{0k}+c_k\ell_k).$ The stable integer feasible set is given by $\mathcal{F}_{\mathrm{int}}
\triangleq
\left\{
\boldsymbol{\ell}\in\{0,1,\dots,\ell_{\max}\}^{N}:
\rho(\boldsymbol{\ell})<1
\right\}.$
Let $\boldsymbol{\ell}_{\mathrm{opt}}^{\mathrm{int}}
\in
\operatorname*{arg\,max}_{
\boldsymbol{\ell}\in\mathcal{F}_{\mathrm{int}}
}
J(\boldsymbol{\ell})$ denote an optimal integer allocation. For each task type, we define
$\ell_k^{\mathrm{floor}}=\lfloor\ell_k^\star\rfloor$
and
$\ell_k^{\mathrm{ceil}}=\lceil\ell_k^\star\rceil$.
We can evaluate all feasible floor--ceiling
combinations and select the allocation with the largest
utility:
\begin{equation}
\boldsymbol{\ell}^{\mathrm{int}}
\in
\operatorname*{arg\,max}_{\substack{
\boldsymbol{\ell}\in\mathcal{F}_{\mathrm{int}}\\
\ell_k\in
\{\ell_k^{\mathrm{floor}},\ell_k^{\mathrm{ceil}}\},
\ k=1,\dots,N
}}
J(\boldsymbol{\ell}).
\label{eq:integer_projection_1}
\end{equation}
This search contains at most $2^N$ candidate allocations.
Since componentwise flooring does not increase any service
time, we have $\rho(\lfloor\boldsymbol{\ell}^{\star}\rfloor)
\leq
\rho(\boldsymbol{\ell}^{\star})
<1.$ Thus, the candidate set is nonempty. The selected allocation satisfies the integer constraints, token bounds, and stability condition.

Since the continuous relaxation contains every feasible
integer allocation, we have
\[
J(\boldsymbol{\ell}^{\star})
\geq
J(\boldsymbol{\ell}_{\mathrm{opt}}^{\mathrm{int}})
\geq
J(\boldsymbol{\ell}^{\mathrm{int}}).
\]
Then, our goal is to find a lower bound to $J(\boldsymbol{\ell}^{\mathrm{int}})$. With the rounding operation, we obtain integer-valued reasoning tokens
$\ell_k^\star-1\leq\ell_k^{\mathrm{int}}\leq\ell_k^\star+1$. By denoting
$c_{\max}=\max_k c_k$, we have
\begin{align}\label{eq:lower_bound_int}
J(\bm{\ell}^{\mathrm{int}})
\geq J^{\mathrm{lb}}(\bm{\ell}^\star)=&
\alpha \sum_{k=1}^N \pi_k\, (A_k (1 - e^{-b_k (\ell_k^\star-1)}) + D_{k} ) \nonumber \\
&\!\!\!\!-\frac{\lambda\mathbb{E}[S^2] + 2c_{\max} }
     {2\left(1 - \lambda (\mathbb{E}[S]+c_{\max})  \right)} -\mathbb{E}[S], \!
\end{align}
where $\mathbb{E}[S]$ and $\mathbb{E}[S^2]$ are evaluated at
$\bm{\ell}^\star$, provided that $\lambda(\mathbb{E}[S]+c_{\max})<1$, which
typically holds since the $c_k$ values are small. The accuracy term follows
since $p_k$ is increasing and $\ell_k^{\mathrm{int}}\geq\ell_k^\star-1$. For
the delay, $t_k(\ell_k^{\mathrm{int}})\leq t_k(\ell_k^\star)+c_{\max}$, so the
first two moments at $\bm{\ell}^{\mathrm{int}}$ are at most
$\mathbb{E}[S]+c_{\max}$ and $\mathbb{E}[S^2]+2c_{\max}\mathbb{E}[S]+c_{\max}^2$.
With these values, the mean system time at $\bm{\ell}^{\mathrm{int}}$ is
smaller than the delay part of \eqref{eq:lower_bound_int} by at least
$\lambda c_{\max}^2/\bigl(2(1-\lambda(\mathbb{E}[S]+c_{\max}))\bigr)\geq 0$.
Therefore, the utility with the integer-valued reasoning tokens is upper
bounded by $J(\bm{\ell}^\star)$ and lower bounded by
$J^{\mathrm{lb}}(\bm{\ell}^\star)$. Building on these single-server results, in the next section we return to the joint routing and token-allocation problem in \eqref{eq:multi_joint_problem} for the heterogeneous multi-server system.
\section{Joint Routing and Token Allocation}
\label{sec:multi_server}

In this section, we return to the joint routing and token-allocation problem
in \eqref{eq:multi_joint_problem}. 
We solve the joint routing and token-allocation problem
\eqref{eq:multi_joint_problem} by alternating between two
subproblems. In Step~A, we optimize routing fractions for fixed
budgets through a globally solved sum-of-ratios formulation
(Section~\ref{sec:routing_update_fixed_tokens}). In Step~B,
the token update for fixed routing decomposes into independent
strictly concave server-wise problems
(Section~\ref{sec:multi_fixed_routing_tokens}).
Both steps preserve the stability margin, and their combination
in Section~\ref{sec:alternating_algorithm} yields nondecreasing
objective values.

\subsection{Routing Update for Fixed Token Budgets}
\label{sec:routing_update_fixed_tokens}

We first fix $\boldsymbol{\ell}$ and consider the routing subproblem. For fixed
$\boldsymbol{\ell}$, all constraints of \eqref{eq:multi_joint_problem} on
$\mathbf{x}$ are linear, and we denote the feasible routing region by
\begin{equation}
\begin{aligned}
\mathcal{X}(\boldsymbol{\ell})\triangleq\Bigl\{\mathbf{x}:{}&
\textstyle\sum_{j=1}^{M}x_{ij}=\pi_i \text{ and } x_{ij}\geq0
\text{ for all } i,j,\\
&d_j(\mathbf{x};\boldsymbol{\ell})\geq\delta \text{ for all } j\Bigr\},
\end{aligned}
\label{eq:routing_region}
\end{equation}
where $d_j(\mathbf{x};\boldsymbol{\ell})$ is defined in
\eqref{eq:routing_stability_margin}. Thus, $\mathcal{X}(\boldsymbol{\ell})$ is
a polytope, and every $\mathbf{x}\in\mathcal{X}(\boldsymbol{\ell})$ satisfies
$0\leq x_{ij}\leq\pi_i$. Next, we define
\begin{equation}
g_{ij}\triangleq\alpha\,p_{ij}(\ell_{ij})-t_{ij}(\ell_{ij}),
\label{eq:gij_def}
\end{equation}
which is the accuracy reward of a type-$i$ query at server $j$ minus its
service time. The waiting time is not included in $g_{ij}$, since it depends
on all queries routed to server $j$. The next lemma writes the routing objective as a sum of ratios.

\begin{lemma}
\label{lem:sum_of_ratios}
For a given $\boldsymbol{\ell}$, for every $\mathbf{x}\in\mathcal{X}(\boldsymbol{\ell})$,
the objective in \eqref{eq:multi_objective_final} can be written as
\begin{align}\nonumber\\[-20pt]
J(\mathbf{x},\boldsymbol{\ell})
=\frac{1}{2}\sum_{j=1}^{M}
\frac{n_j(\mathbf{x};\boldsymbol{\ell})}{d_j(\mathbf{x};\boldsymbol{\ell})},\label{eq:sum_of_ratios_final}\\[-20pt]\nonumber
\end{align}
where $d_j(\mathbf{x};\boldsymbol{\ell})$ is defined in
(\ref{eq:routing_stability_margin}) and $n_j(\mathbf{x};\boldsymbol{\ell})$ is given by
\begin{align}
n_j(\mathbf{x};\boldsymbol{\ell})\!\triangleq\!
2 d_j(\mathbf{x};\boldsymbol{\ell})\!\sum_{i=1}^{N}x_{ij}g_{ij}\!-\!\lambda\!\left(\!\sum_{i=1}^{N}x_{ij}\!\right)
\!\!\left(\!\sum_{i=1}^{N}x_{ij}t_{ij}^{2}(\ell_{ij})\!\right)\!.\label{eq:nj_final}
\end{align}
Here, $d_j(\mathbf{x};\boldsymbol{\ell})$ is affine and
$n_j(\mathbf{x};\boldsymbol{\ell})$ is quadratic in $\mathbf{x}$. 
Moreover, let the constant $C$ satisfy $C\delta\!>\!2|g_{ij}|$ for all $i$ and
$j$. Then, for all $\mathbf{x}\!\in\!\mathcal{X}(\boldsymbol{\ell})$ and all $j$, we have $d_j(\mathbf{x};\boldsymbol{\ell})\!\geq\!\delta$ and
\begin{equation}
Cd_j(\mathbf{x};\boldsymbol{\ell})-n_j(\mathbf{x};\boldsymbol{\ell})
\geq C\delta-2\max_{i}|g_{ij}|>0.
\label{eq:positive_ratios}
\end{equation}
Furthermore, maximizing $J(\mathbf{x},\boldsymbol{\ell})$ over
$\mathcal{X}(\boldsymbol{\ell})$ is equivalent to solving
\begin{equation}
\min_{\mathbf{x}\in\mathcal{X}(\boldsymbol{\ell})}\
\frac{1}{2}\sum_{j=1}^{M}
\frac{Cd_j(\mathbf{x};\boldsymbol{\ell})-n_j(\mathbf{x};\boldsymbol{\ell})}
{d_j(\mathbf{x};\boldsymbol{\ell})},
\label{eq:routing_transformed_problem}
\end{equation}
whose objective equals $MC/2-J(\mathbf{x},\boldsymbol{\ell})$.
\end{lemma}

\begin{IEEEproof}
By \eqref{eq:gij_def}, the first two terms in \eqref{eq:multi_objective_final}
combine into $\sum_{j=1}^{M}\sum_{i=1}^{N}x_{ij}g_{ij}$. The denominator of
the queueing term of server $j$ in \eqref{eq:multi_objective_final} is
$d_j(\mathbf{x};\boldsymbol{\ell})$, which is at least $\delta$ on
$\mathcal{X}(\boldsymbol{\ell})$. Thus, by writing
$\sum_{i=1}^{N}x_{ij}g_{ij}$ over the common denominator
$d_j(\mathbf{x};\boldsymbol{\ell})$ for each server, we obtain
\eqref{eq:sum_of_ratios_final} with the numerator in \eqref{eq:nj_final}.
Since $d_j(\mathbf{x};\boldsymbol{\ell})$ is affine in $\mathbf{x}$ and each
sum in \eqref{eq:nj_final} is linear in $\mathbf{x}$,
$n_j(\mathbf{x};\boldsymbol{\ell})$ is quadratic in $\mathbf{x}$.

Next, let $\mathbf{x}\in\mathcal{X}(\boldsymbol{\ell})$. Then,
$d_j(\mathbf{x};\boldsymbol{\ell})\geq\delta$ by \eqref{eq:routing_region},
and $d_j(\mathbf{x};\boldsymbol{\ell})\leq1$ since
$x_{ij}t_{ij}(\ell_{ij})\geq0$. Since the second term in \eqref{eq:nj_final}
is nonpositive and $\sum_{i=1}^{N}x_{ij}\leq1$, we obtain
\begin{equation}
n_j(\mathbf{x};\boldsymbol{\ell})
\leq2d_j(\mathbf{x};\boldsymbol{\ell})\sum_{i=1}^{N}x_{ij}|g_{ij}|
\leq2\max_{i}|g_{ij}|.
\label{eq:nj_upper_bound}
\end{equation}
Since $Cd_j(\mathbf{x};\boldsymbol{\ell})\geq C\delta$ and
$C\delta>2\max_{i}|g_{ij}|$, \eqref{eq:nj_upper_bound} gives
\eqref{eq:positive_ratios}. Finally, by \eqref{eq:sum_of_ratios_final}, the
objective in \eqref{eq:routing_transformed_problem} is
\[
\frac{1}{2}\sum_{j=1}^{M}\biggl(C-
\frac{n_j(\mathbf{x};\boldsymbol{\ell})}{d_j(\mathbf{x};\boldsymbol{\ell})}\biggr)
=\frac{MC}{2}-J(\mathbf{x},\boldsymbol{\ell}).
\]
Thus, the minimizers of \eqref{eq:routing_transformed_problem} are the
maximizers of $J(\mathbf{x},\boldsymbol{\ell})$ over
$\mathcal{X}(\boldsymbol{\ell})$.
\end{IEEEproof}

By Lemma~\ref{lem:sum_of_ratios}, Step~A solves
\eqref{eq:routing_transformed_problem}. Replacing each ratio $n_j/d_j$ in
\eqref{eq:sum_of_ratios_final} by $C-n_j/d_j$ turns the maximization of
$J(\mathbf{x},\boldsymbol{\ell})$ into a minimization whose numerators are
positive. Thus, \eqref{eq:routing_transformed_problem} minimizes a sum of
ratios with positive coefficients, quadratic numerators, and affine
denominators over a bounded region defined by linear constraints. Since
affine functions and linear constraints are special cases of quadratic ones,
\eqref{eq:routing_transformed_problem} belongs to the class of
sum-of-quadratic-ratios problems considered in \cite{ji2012sum}. Moreover, by
Lemma~\ref{lem:sum_of_ratios}, every numerator and denominator in
\eqref{eq:routing_transformed_problem} is bounded below by a positive
constant on $\mathcal{X}(\boldsymbol{\ell})$. Each of them is also bounded
above, since it is continuous on the compact set
$\mathcal{X}(\boldsymbol{\ell})$. These are the boundedness conditions
required in \cite{ji2012sum}. 
For fixed budgets, Step~A is a static probabilistic
load-balancing problem \cite{tantawi1985static}, including
multiclass allocation \cite{borst1995allocation}.
Unlike the concave single-class routing objective,
heterogeneous service times introduce the potentially
indefinite quadratic factor
$s_j\bar{u}_j=(\sum_i x_{ij})(\sum_i x_{ij}t_{ij}^2)$
in \eqref{eq:multi_objective_final}. Thus, the classical
convexity argument does not directly extend,
motivating our global solver.

We solve \eqref{eq:routing_transformed_problem} using the branch-and-bound
algorithm in \cite{ji2012sum}. This algorithm first transforms
\eqref{eq:routing_transformed_problem} into an equivalent sum-of-linear-ratios
problem with quadratic constraints. At each node, it constructs linear
relaxations of the quadratic terms and solves the resulting linear program,
whose optimal value is a lower bound on the objective over that node. It then
refines the partition of the search region and discards the nodes whose lower
bounds cannot improve the current incumbent. As the partition is refined, the
relaxations become asymptotically tight. By the convergence result in
\cite{ji2012sum}, the algorithm converges to a global minimizer of
\eqref{eq:routing_transformed_problem}, and it stops at an
$\varepsilon_{\mathrm{BB}}$-global minimizer when a tolerance
$\varepsilon_{\mathrm{BB}}>0$ is used. Since the objective in \eqref{eq:routing_transformed_problem} equals
$MC/2-J(\mathbf{x},\boldsymbol{\ell})$, the returned routing maximizes $J(\mathbf{x},\boldsymbol{\ell})$ over
$\mathcal{X}(\boldsymbol{\ell})$ within $\varepsilon_{\mathrm{BB}}$. We
initialize the incumbent with the current routing, so that Step~A does not
decrease the objective. Local constrained refinement improves feasible incumbents over $\mathcal{X}(\boldsymbol{\ell})$. A candidate is accepted only if it is feasible and improves $J$, and the branch-and-bound bounds are not modified.  This global guarantee applies to the routing
subproblem for fixed $\boldsymbol{\ell}$.

\subsection{Token-Budget Update for Fixed Routing}
\label{sec:multi_fixed_routing_tokens}

Next, we fix the routing fractions $\mathbf{x}$ and update the budgets. Recall
that $s_j=\sum_{i=1}^{N}x_{ij}$ is the fraction of queries routed to server $j$
and $\lambda_j=\lambda s_j$ is its arrival rate in \eqref{eq:lambda_j}. The budgets of server $j$ affect only its accuracy and service-time moments. Thus, the token update decomposes across the servers.

Consider a server with $s_j>0$. We denote its active task types by
$\mathcal I_j\triangleq\{i:x_{ij}>0\}$ and its active budgets by
$\boldsymbol{\ell}_j\triangleq(\ell_{ij})_{i\in\mathcal I_j}$. A query served
at server $j$ is of type $i$ with probability
\begin{equation}
q_{ij}\triangleq\frac{x_{ij}}{s_j},\qquad i\in\mathcal I_j.
\label{eq:qij_fixed_routing}
\end{equation}
Then, the first two service-time moments in \eqref{eq:multi_service_moments}
become
\begin{align}
m_j(\boldsymbol{\ell}_j)&\triangleq\mathbb{E}[S_j]
=\sum_{i\in\mathcal I_j}q_{ij}t_{ij}(\ell_{ij}),
\label{eq:server_j_first_moment}\\
u_j(\boldsymbol{\ell}_j)&\triangleq\mathbb{E}[S_j^2]
=\sum_{i\in\mathcal I_j}q_{ij}t_{ij}^{2}(\ell_{ij}),
\label{eq:server_j_second_moment}
\end{align}
These normalized moments satisfy $m_j=\bar m_j/s_j$ and $u_j=\bar u_j/s_j$.
We define the server-wise objective as
\begin{equation}
\begin{aligned}
\!J_j(\boldsymbol{\ell}_j)\!\triangleq{}\!
\alpha\sum_{i\in\mathcal I_j}q_{ij}p_{ij}(\ell_{ij})
\!-\!m_j(\boldsymbol{\ell}_j)\!-\!\frac{\lambda_ju_j(\boldsymbol{\ell}_j)}
{2\bigl(1-\lambda_jm_j(\boldsymbol{\ell}_j)\bigr)}.\!\!
\end{aligned}
\label{eq:server_j_token_objective}
\end{equation}
That is, $J_j(\boldsymbol{\ell}_j)$ is the utility per query routed to server
$j$. By \eqref{eq:multi_objective_final}, we have
$J(\mathbf{x},\boldsymbol{\ell})=\sum_{j:s_j>0}s_jJ_j(\boldsymbol{\ell}_j)$
for fixed $\mathbf{x}$. Since $s_j$ is constant in Step~B, we maximize each
$J_j(\boldsymbol{\ell}_j)$ separately. The budgets of inactive routes, with
$x_{ij}=0$, and of unused servers, with $s_j=0$, affect neither the objective
nor the stability constraints, and Step~B keeps them unchanged.

We now write the constraints of \eqref{eq:multi_joint_problem} for server $j$.
Since $\lambda_jm_j(\boldsymbol{\ell}_j)=\lambda\bar{m}_j$, the margin
constraint of server $j$ in \eqref{eq:multi_joint_problem} reads
$\lambda_jm_j(\boldsymbol{\ell}_j)\leq1-\delta$. By using \eqref{eq:multi_tij},
we write it as a linear constraint on $\boldsymbol{\ell}_j$. For that, we
define $a_{ij}\triangleq\lambda_jq_{ij}c_{ij}=\lambda x_{ij}c_{ij}$ and $\beta_j\triangleq1-\delta-\lambda_j\sum_{i\in\mathcal I_j}q_{ij}t_{0,ij},
$ where $a_{ij}$ is the increase in the utilization of server $j$ per reasoning
token of a type-$i$ query, and $\beta_j$ is the utilization that the margin
leaves for reasoning tokens. Then, the feasible set of the server-wise problem
is
\begin{align}\nonumber\\[-20pt]
\mathcal C_j(\mathbf{x})\triangleq\Bigl\{\boldsymbol{\ell}_j\in
[0,\ell_{\max}]^{|\mathcal I_j|}:
\sum_{i\in\mathcal I_j}a_{ij}\ell_{ij}\leq\beta_j\Bigr\},
\label{eq:server_j_margin_set}\\[-20pt]\nonumber
\end{align}
and Step~B solves
\begin{align}\nonumber\\[-20pt]
\max_{\boldsymbol{\ell}_j\in\mathcal C_j(\mathbf{x})}J_j(\boldsymbol{\ell}_j)
\qquad\text{for every } j \text{ with } s_j>0.
\label{eq:serverwise_token_update}\\[-20pt]\nonumber
\end{align}
The set $\mathcal C_j(\mathbf{x})$ is compact and convex, and it contains
every budget vector that \eqref{eq:multi_joint_problem} permits for the fixed
routing $\mathbf{x}$. In Algorithm~\ref{alg:multi_alt}, it is also nonempty,
since Step~A returns a routing that satisfies the margin constraints with the
current budgets. In particular, $\beta_j\geq0$. Since $c_{ij}>0$, we have
$a_{ij}>0$ for $i\in\mathcal I_j$, and $\beta_j=0$ forces all active budgets
to zero.

The objective in \eqref{eq:server_j_token_objective} has the same structure as
the single-server objective in \eqref{eq:objective}, with $\pi_k$ and $\lambda$
replaced by $q_{ij}$ and $\lambda_j$. Since $q_{ij}>0$ for
$i\in\mathcal I_j$ and $1-\lambda_jm_j(\boldsymbol{\ell}_j)\geq\delta$ on
$\mathcal C_j(\mathbf{x})$, the proof of Lemma~\ref{lem:concavity} shows that
$J_j(\boldsymbol{\ell}_j)$ is strictly concave on $\mathcal C_j(\mathbf{x})$.
Hence, \eqref{eq:serverwise_token_update} has a unique maximizer.

\subsubsection{Projected Gradient Update}
The fixed-point update in \eqref{eq:proj_fp_iteration_LK} handles only box
constraints, whereas the margin constraint in \eqref{eq:server_j_margin_set}
couples the active budgets. Thus, we solve \eqref{eq:serverwise_token_update}
by the projected gradient ascent in \eqref{eq:gd_update_v2}, applied to $J_j$
with a step size $\eta_j$ and with the projection onto $[0,\ell_{\max}]^N$
replaced by the Euclidean projection onto $\mathcal C_j(\mathbf{x})$. We
initialize the iterations with the current budgets, which belong to
$\mathcal C_j(\mathbf{x})$. Since every iterate is a projection onto
$\mathcal C_j(\mathbf{x})$, it satisfies the margin constraint.

We note that the projection onto $\mathcal C_j(\mathbf{x})$ reduces to a
scalar search. For a vector $\mathbf{y}=(y_i)_{i\in\mathcal I_j}$ and
$\tau\geq0$, let
\begin{equation}
z_i(\tau)\triangleq\min\bigl\{\ell_{\max},\max\{0,y_i-\tau a_{ij}\}\bigr\},
\qquad i\in\mathcal I_j.
\label{eq:server_j_projection_components}
\end{equation}
By the KKT conditions of the projection problem, the projection of
$\mathbf{y}$ is $\mathbf{z}(0)$ if
$\sum_{i\in\mathcal I_j}a_{ij}z_i(0)\leq\beta_j$, and $\mathbf{z}(\tau)$
otherwise, where $\tau>0$ is the multiplier of the margin constraint and
solves $\sum_{i\in\mathcal I_j}a_{ij}z_i(\tau)=\beta_j$. The left-hand side of
this equation is continuous and nonincreasing in $\tau$, and it is zero at
$\tau=\max_{i\in\mathcal I_j}\max\{y_i,0\}/a_{ij}$. The left-hand side is piecewise linear in $\tau$, with breakpoints at $\max\{y_i-\ell_{\max},0\}/a_{ij}$ and $\max\{y_i,0\}/a_{ij}$, so $\tau$ is found exactly by sorting the breakpoints and interpolating linearly on the segment where the sum crosses $\beta_j$.

Next, we choose the step size. Since every term in the margin constraint is
nonnegative, each active budget satisfies $\ell_{ij}\leq\beta_j/a_{ij}$ on
$\mathcal C_j(\mathbf{x})$. Thus, the proof of Lemma~\ref{lem:lipschitz_bound}
applies on $\mathcal C_j(\mathbf{x})$ with $\pi_k$, $\lambda$, and
$1-\rho_{\max}$ replaced by $q_{ij}$, $\lambda_j$, and $\delta$, and with $t_k^{\max}$ replaced by $t_{0,ij}+c_{ij}\min\{\ell_{\max},\beta_j/a_{ij}\}$, and with $\mathbb{E}[S^2]_{\max}$ formed from these values and the weights $q_{ij}$. This gives a Lipschitz constant $L_{J,j}$ for $\nabla J_j$ on
$\mathcal C_j(\mathbf{x})$, without requiring the box
$[0,\ell_{\max}]^{|\mathcal I_j|}$ to lie within the stability region. As in
\eqref{eq:eta_final_v2}, any step size $0\!<\!\eta_j\!<\!2/L_{J,j}$ ensures that the
iterates converge to the unique maximizer of
\eqref{eq:serverwise_token_update}
\cite[Prop.~2.3.2]{bertsekas1999nonlinear}. The Lipschitz
continuity of $\!\nabla J_j\!$ and the optimality condition of the projection also
imply that no iteration decreases $J_j$.
\vspace{-0.1cm}
\subsection{Alternating Optimization Algorithm}
\label{sec:alternating_algorithm}

Algorithm~\ref{alg:multi_alt} combines the routing update in
Section~\ref{sec:routing_update_fixed_tokens} with the token update in
Section~\ref{sec:multi_fixed_routing_tokens}. We first initialize the routing fractions uniformly as
\begin{equation}\label{eq:uniform_initial_routing}
x_{ij}^{(0)}=\frac{\pi_i}{M},\qquad i=1,\dots,N,\quad j=1,\dots,M,
\end{equation}
provided that this routing satisfies the stability-margin constraints with zero reasoning-token budgets. Otherwise, we initialize the budgets to zero and obtain a feasible $\mathbf x^{(0)}$ by solving the linear feasibility problem \eqref{eq:xij_constraints}--\eqref{eq:zero_token_feasibility}.
Before the first routing update, we optimize the token budgets for the fixed initial routing $\mathbf x^{(0)}$. For each active server we solve
\begin{equation}\label{eq:initial_token_optimization}
\boldsymbol\ell_j^{(0)}\approx\argmax_{\boldsymbol\ell_j\in\mathcal C_j(\mathbf x^{(0)})}J_j(\boldsymbol\ell_j),\qquad s_j^{(0)}>0,
\end{equation}
using projected gradient ascent. Budgets on inactive routes are preserved. Consequently, the first routing update evaluates the servers at their optimized initial reasoning-token budgets, rather than using only their zero-token accuracies $p_{ij}(0)=D_{ij}$. In Step~A, the
branch-and-bound algorithm starts with the current routing as its incumbent.
In Step~B, the current budgets belong to $\mathcal C_j(\mathbf{x}^{(r+1)})$ for
every server, since Step~A returns a routing that satisfies the margin
constraints with these budgets. Thus, both steps operate on the feasible
region of \eqref{eq:multi_joint_problem}.

\begin{algorithm}[!t]
\caption{Alternating Optimization with a Common Stability Margin}
\label{alg:multi_alt}
\begin{algorithmic}
\STATE \textbf{Input:} Parameters
$\{\pi_i,A_{ij},b_{ij},D_{ij},t_{0,ij},c_{ij}\}$, $\lambda$, $\alpha$,
$\ell_{\max}$, $\delta$, and tolerances $\varepsilon_{\mathrm{BB}}$,
$\varepsilon_{\mathrm{in}}$, $\varepsilon_{\mathrm{out}}$.
\STATE Initialize $x_{ij}^{(0)}\leftarrow\pi_i/M$ and $\ell_{ij}^{(0)}\leftarrow0$ for all $i,j$.
\IF{$\mathbf x^{(0)}$ violates the zero-budget stability margin}
\STATE Find feasible $\mathbf x^{(0)}$ by solving the linear feasibility problem \eqref{eq:xij_constraints}--\eqref{eq:zero_token_feasibility}.
\ENDIF
\STATE \textbf{Initial token optimization:}
\FOR{each server $j$ with $s_j^{(0)}>0$}
\STATE Compute $q_{ij}$, $\mathcal I_j$, and $\mathcal C_j(\mathbf x^{(0)})$.
\STATE Starting from zero active budgets, solve \eqref{eq:serverwise_token_update} using projected gradient ascent with $0<\eta_j<2/L_{J,j}$ until $\|\boldsymbol\ell_j^{(n+1)}-\boldsymbol\ell_j^{(n)}\|_2\leq\varepsilon_{\mathrm{in}}$, accepting only feasible and nondecreasing updates.
\STATE Store the resulting active budgets in $\boldsymbol\ell^{(0)}$.
\ENDFOR
\FOR{$r=0,1,2,\ldots$}
\STATE \textbf{Step A:} With $\boldsymbol{\ell}^{(r)}$ fixed, solve
\eqref{eq:routing_transformed_problem} by the branch-and-bound algorithm in
\cite{ji2012sum} with tolerance $\varepsilon_{\mathrm{BB}}$ and initial
incumbent $\mathbf{x}^{(r)}$, and denote the output by $\mathbf{x}^{(r+1)}$.
\STATE Set $\boldsymbol{\ell}^{(r+1)}\leftarrow\boldsymbol{\ell}^{(r)}$.
\STATE \textbf{Step B:}
\FOR{each server $j$ with $s_j>0$ under $\mathbf{x}^{(r+1)}$}
\STATE Compute $q_{ij}$, $\mathcal I_j$, and
$\mathcal C_j(\mathbf{x}^{(r+1)})$.
\STATE Starting from the active budgets in $\boldsymbol{\ell}^{(r+1)}$, apply
\eqref{eq:gd_update_v2} to $J_j$ with the projection onto
$\mathcal C_j(\mathbf{x}^{(r+1)})$ and $0<\eta_j<2/L_{J,j}$ until
$\|\boldsymbol{\ell}_j^{(n+1)}-\boldsymbol{\ell}_j^{(n)}\|_2
\leq\varepsilon_{\mathrm{in}}$, accepting only feasible and nondecreasing
updates.
\STATE Store the resulting active budgets in $\boldsymbol{\ell}^{(r+1)}$.
\ENDFOR
\STATE Keep the budgets of inactive routes and unused servers unchanged.
\IF{$J(\mathbf{x}^{(r+1)},\boldsymbol{\ell}^{(r+1)})
-J(\mathbf{x}^{(r)},\boldsymbol{\ell}^{(r)})<\varepsilon_{\mathrm{out}}$}
\STATE Stop.
\ENDIF
\ENDFOR
\STATE \textbf{Output:}
$(\mathbf{x}^\star,\boldsymbol{\ell}^\star)
=(\mathbf{x}^{(r+1)},\boldsymbol{\ell}^{(r+1)})$ and
$v_{ij}^\star=x_{ij}^\star/\pi_i$.
\end{algorithmic}
\end{algorithm}

\begin{proposition}
\label{prop:monotone_multi}
Let $(\mathbf{x}^{(0)},\boldsymbol{\ell}^{(0)})$ be feasible for
\eqref{eq:multi_joint_problem}, and let
$J^{(r)}\triangleq J(\mathbf{x}^{(r)},\boldsymbol{\ell}^{(r)})$. Then, every
iterate $(\mathbf{x}^{(r)},\boldsymbol{\ell}^{(r)})$ of
Algorithm~\ref{alg:multi_alt} is feasible for \eqref{eq:multi_joint_problem},
and $J^{(r)}$ is nondecreasing in $r$ and bounded above by $\alpha$. If
$\varepsilon_{\mathrm{out}}=0$, $J^{(r)}$ converges to a finite limit. If
$\varepsilon_{\mathrm{out}}>0$, Algorithm~\ref{alg:multi_alt} stops after at
most $\lfloor(\alpha-J^{(0)})/\varepsilon_{\mathrm{out}}\rfloor+1$ outer
iterations.
\end{proposition}

\begin{IEEEproof}
In Step~A, the output $\mathbf{x}^{(r+1)}$ belongs to
$\mathcal{X}(\boldsymbol{\ell}^{(r)})$, and its objective value is at least
that of the incumbent $\mathbf{x}^{(r)}$. Thus,
$(\mathbf{x}^{(r+1)},\boldsymbol{\ell}^{(r)})$ is feasible and
$J(\mathbf{x}^{(r+1)},\boldsymbol{\ell}^{(r)})\geq J^{(r)}$. In Step~B, every
accepted update keeps the active budgets in $\mathcal C_j(\mathbf{x}^{(r+1)})$
and does not decrease $J_j$, and the remaining budgets affect neither the
objective nor the stability constraints. Since
$J(\mathbf{x}^{(r+1)},\boldsymbol{\ell})=\sum_{j:s_j>0}s_jJ_j(\boldsymbol{\ell}_j)$,
the pair $(\mathbf{x}^{(r+1)},\boldsymbol{\ell}^{(r+1)})$ is feasible and
$J^{(r+1)}\geq J(\mathbf{x}^{(r+1)},\boldsymbol{\ell}^{(r)})\geq J^{(r)}$. By
induction, every iterate is feasible and $\{J^{(r)}\}$ is nondecreasing.
Since the response accuracy is at most one and the mean system time is
nonnegative, \eqref{eq:multi_utility_general} gives $J^{(r)}\leq\alpha$. Thus,
if $\varepsilon_{\mathrm{out}}=0$, $\{J^{(r)}\}$ converges to a finite limit.
If $\varepsilon_{\mathrm{out}}>0$ and Algorithm~\ref{alg:multi_alt} does not
stop in the first $K$ outer iterations, then
$J^{(r+1)}-J^{(r)}\geq\varepsilon_{\mathrm{out}}$ for $r=0,\dots,K-1$. Summing
these inequalities gives $K\varepsilon_{\mathrm{out}}\leq J^{(K)}-J^{(0)}
\leq\alpha-J^{(0)}$, which proves the bound on the number of outer
iterations.
\end{IEEEproof}

Each Step~A stops after finitely many branch-and-bound iterations when
$\varepsilon_{\mathrm{BB}}>0$, since the lower and upper bounds in
\cite{ji2012sum} converge to the optimal value. Similarly, each Step~B stops
after finitely many inner iterations when $\varepsilon_{\mathrm{in}}>0$, since
the inner iterates converge.

Proposition~\ref{prop:monotone_multi} concerns the objective values. Step~A
solves the routing subproblem globally for fixed budgets, and Step~B converges
to the unique maximizer of each server-wise problem for fixed routing.
We call $(\mathbf{x}^\star,\boldsymbol{\ell}^\star)$ the
\emph{optimized static policy}. Here and in
Section~\ref{sec:multi_server_results}, the stars mark
Algorithm~\ref{alg:multi_alt}'s output, not a global optimum of the
nonconvex joint problem, unlike the single-server $\boldsymbol{\ell}^\star$. We note that Step~B updates only the budgets of active routes. Hence,
Step~A evaluates a route with $x_{ij}=0$ at its stored budget, and the
returned policy can depend on the initial budgets of the routes that remain
inactive.

Algorithm~\ref{alg:multi_alt} operates on continuous budgets, and we convert
its output to integer budgets after it stops. As discussed in
Section~\ref{sec:joint_problem}, componentwise flooring preserves the margin
constraints in \eqref{eq:multi_joint_problem}, since it does not increase any
service time. Nearest rounding or a floor--ceil search can also be used, provided that only feasible candidates are retained.

\par\smallskip
\noindent\textbf{Computational cost.}
Step~A has $NM$ routing variables, subject to $N$ routing-sum
constraints, and $M$ ratios. Step~B solves $M$ independent
strictly concave subproblems, each with at most $N$ active budgets.
The projection onto $\mathcal{C}_j(\mathbf{x})$ sorts at most
$2|\mathcal{I}_j|$ breakpoints and costs
$\mathcal{O}(|\mathcal{I}_j|\log |\mathcal{I}_j|)$, hence $\mathcal{O}(N\log N)$ per
server. Unlike Step~B, globally solving Step~A by branch-and-bound
has no asserted polynomial worst-case bound on the number of nodes;
as in generic spatial branch-and-bound, this number can grow
exponentially with problem size. Step~A is thus the potential
computational bottleneck. Algorithm~\ref{alg:multi_alt} runs offline whenever $\lambda$, $\{\pi_i\}$, or the fitted accuracy and service-time profiles change, and its execution time is the delay before the updated policy can be deployed.

\vspace{-0.3cm}
\section{Numerical Results}
\label{sec:numerical_results}
We evaluate the single- and multi-server formulations with six equally likely task types ($\pi_i=1/6$): AIME \cite{zhang2025aime}, GSM8K \cite{cobbe2021gsm8k}, GPQA \cite{rein2023gpqa}, CRUXEval \cite{gu2024cruxeval}, BBH \cite{suzgun2022bbh}, and ARC-Challenge \cite{clark2018arc}. The LLMs run without batching on separate NVIDIA A100 (80\,GB) GPU instances using Hugging Face Transformers, bfloat16, and temperature $0.1$. Budget forcing controls the reasoning length; the JSON final answer is capped at 128 tokens. Generation ends at the end-of-sequence token or this cap.

For model fitting, we measure per-request service time without
queueing, from prefill to the last generated token. In deployment,
each worker serves FIFO, and response, waiting, and service times
are obtained from arrival, service-start, and completion timestamps;
response times include dispatch and communication.
Poisson arrivals are pre-generated. Fitting and deployment use
disjoint question pools. For each deployment run, questions are
randomly selected without replacement from the corresponding
task-specific held-out pools. When a task-specific pool is exhausted,
it is reshuffled and reused. Thus, question sequences vary across
runs, although individual questions may reappear. The JSON field
\texttt{answer} is scored by task-specific normalized exact matching;
invalid JSON is considered incorrect.

We use $\delta=0.01$ for single-server optimization and $\delta=0.05$ for Algorithm~\ref{alg:multi_alt}, with $(\varepsilon_{\rm BB},\varepsilon_{\rm in},\varepsilon_{\rm out})=(10^{-3},10^{-3},10^{-4})$. Single-server experiments process 10,000 arrivals; each real multi-server run processes 1,000.

\paragraph*{Computational cost}
We evaluate the computational cost of
Algorithm~\ref{alg:multi_alt} for the multi-server
setting with $N=6$, $M=3$, $\lambda=0.2$, and
$\alpha=200$. The algorithm, implemented in Python 
using branch-and-bound for Step~A and
projected gradient ascent for Step~B requires
7 outer iterations and evaluates 29,977
branch-and-bound LP nodes. The total execution time was 198.43 seconds on an
AMD Ryzen 9 8945HX processor running Windows 11,
with 198.37 seconds spent in Step~A and 0.049 seconds in Step~B and
initialization. The budget optimization requires
420 projected-gradient iterations, including
initialization. The resulting utility is
$J=96.7382$. These measurements indicate that
the global routing optimization dominates the
computational cost.

\subsection{Single-Server Experiments}
\label{sec:single_server_results}
We first deploy Qwen3-8B \cite{qwen3_report} with $\lambda=0.1$, $\alpha=30$, and $\ell_{\max}=32{,}768$ tokens. This nominal context-length cap does not bind at any reported optimum. A FIFO run processes 10,000 Poisson arrivals and records service times and correctness.

\subsubsection{Model Fit and Optimal Budgets}
For each task and budget, we evaluate 250 instances, averaged over three independent runs, and fit \eqref{eq:single_accuracy} and \eqref{eqn:reasoning_time}. The fits appear in Fig.~\ref{fig:three_model_accuracy} and Table~\ref{tab:multi_fit}. Using unrounded parameters, the optimal budgets in table order are $\boldsymbol\ell^\star=(0,340.5,0,0,345.0,30.1)$, implemented by the floor--ceiling search \eqref{eq:integer_projection_1}. We solve the relaxed problem by margin-constrained projected gradient ascent with analytical gradients, Barzilai--Borwein steps, monotone Armijo backtracking, and a projected-gradient tolerance of $10^{-9}$. Starting at zero, the fixed-point iteration \eqref{eq:proj_fp_iteration_LK} on $[0,743]^6$ gives $(0,340.9,0,0,346.2,30.1)$ from the table's rounded parameters.

GSM8K and BBH receive the largest budgets whereas AIME, GPQA, and CRUXEval receive zero because their marginal accuracy gains do not offset the service and waiting-time costs at this operating point. ARC-Challenge receives a small budget because its accuracy rises quickly before saturating. The fitted offset $D_k$ contributes to task accuracy but does not change with the budget. Thus, even a task with nonzero baseline accuracy can optimally receive zero reasoning tokens. These conclusions are specific to the measured curves and to the operating point $(\lambda,\alpha)$, rather than universal task rankings.

\subsubsection{Performance Under Alternative Allocation Policies}
\begin{figure}[!t]
\centering
\includegraphics[width=0.7\columnwidth]{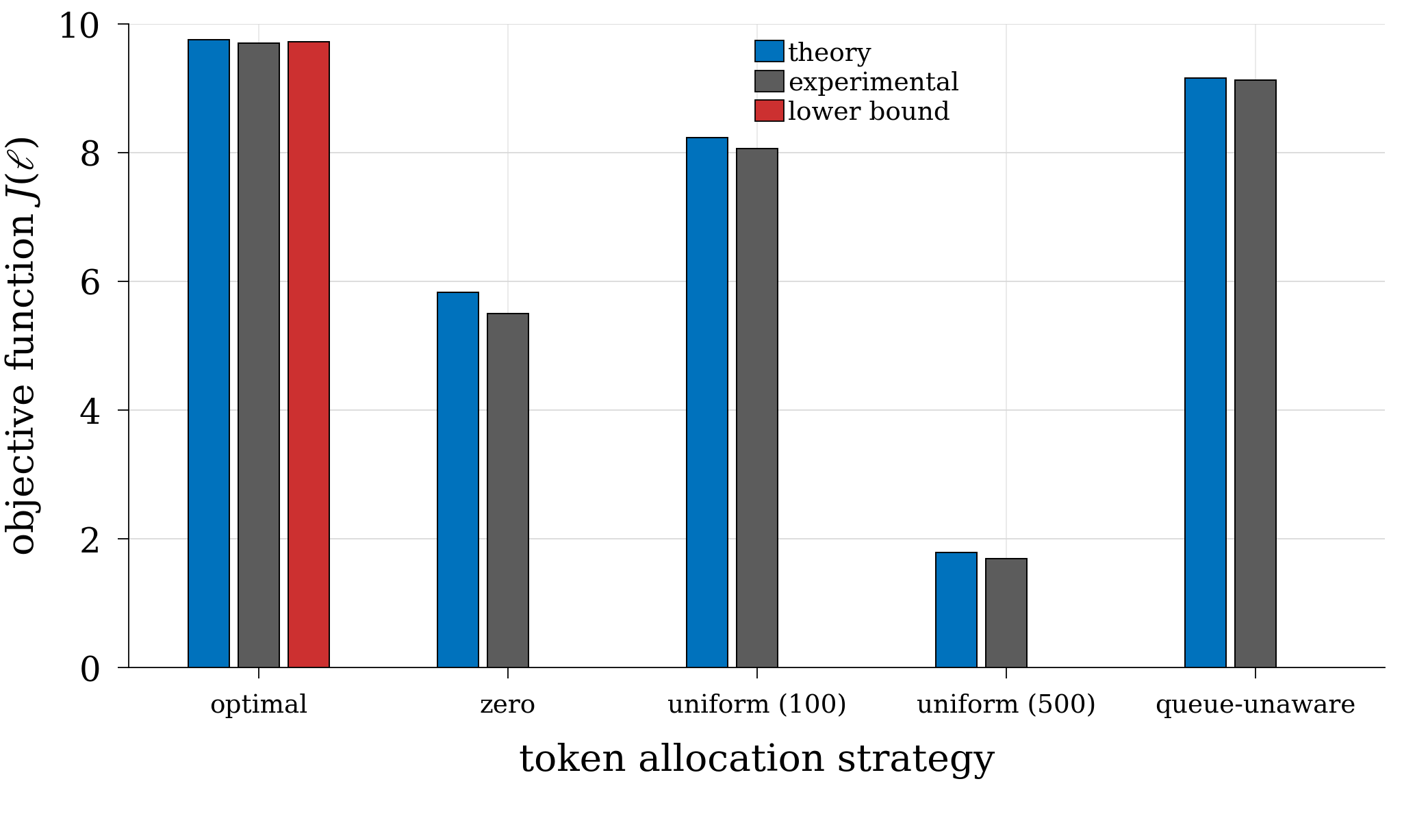} \vspace{-0.4cm}
\caption{Theoretical and experimental utility $J(\boldsymbol{\ell})$
for the optimized allocation, uniform budgets ($\ell_k\in\{0,100,500\}$),
and queue-unaware allocation. The red bar shows the rounding lower bound
for the optimized allocation. Experimental bars show the means of three
independent runs with 10,000 arrivals each.}
\label{fig:J_bar}\vspace{-0.5cm}
\end{figure}

Fig.~\ref{fig:J_bar} compares the queue-aware optimum against uniform
budgets and a queue-unaware heterogeneous allocation. The queue-unaware
policy independently maximizes $\alpha p_k(\ell_k)-t_k(\ell_k)$ for
each task, without accounting for the waiting time imposed on other
queries. This gives $\ell_k=[\ln(\alpha A_k b_k/c_k)/b_k]_+$ and the
integer budget vector $(0,498,0,0,619,31)$. Although this policy achieves
higher theoretical accuracy than the queue-aware optimum ($0.438$ versus
$0.398$), its mean system time increases from $2.18$\,s to $3.99$\,s, yielding
a $6.1\%$ lower theoretical utility ($9.16$ versus $9.75$). The measured
queue-unaware utility is $9.126$. Thus, heterogeneous budgeting alone does
not capture the waiting-time externality.

\subsubsection{Sensitivity to the GSM8K Budget}
\begin{figure}[!t]
\centering
\includegraphics[width=0.7\columnwidth]{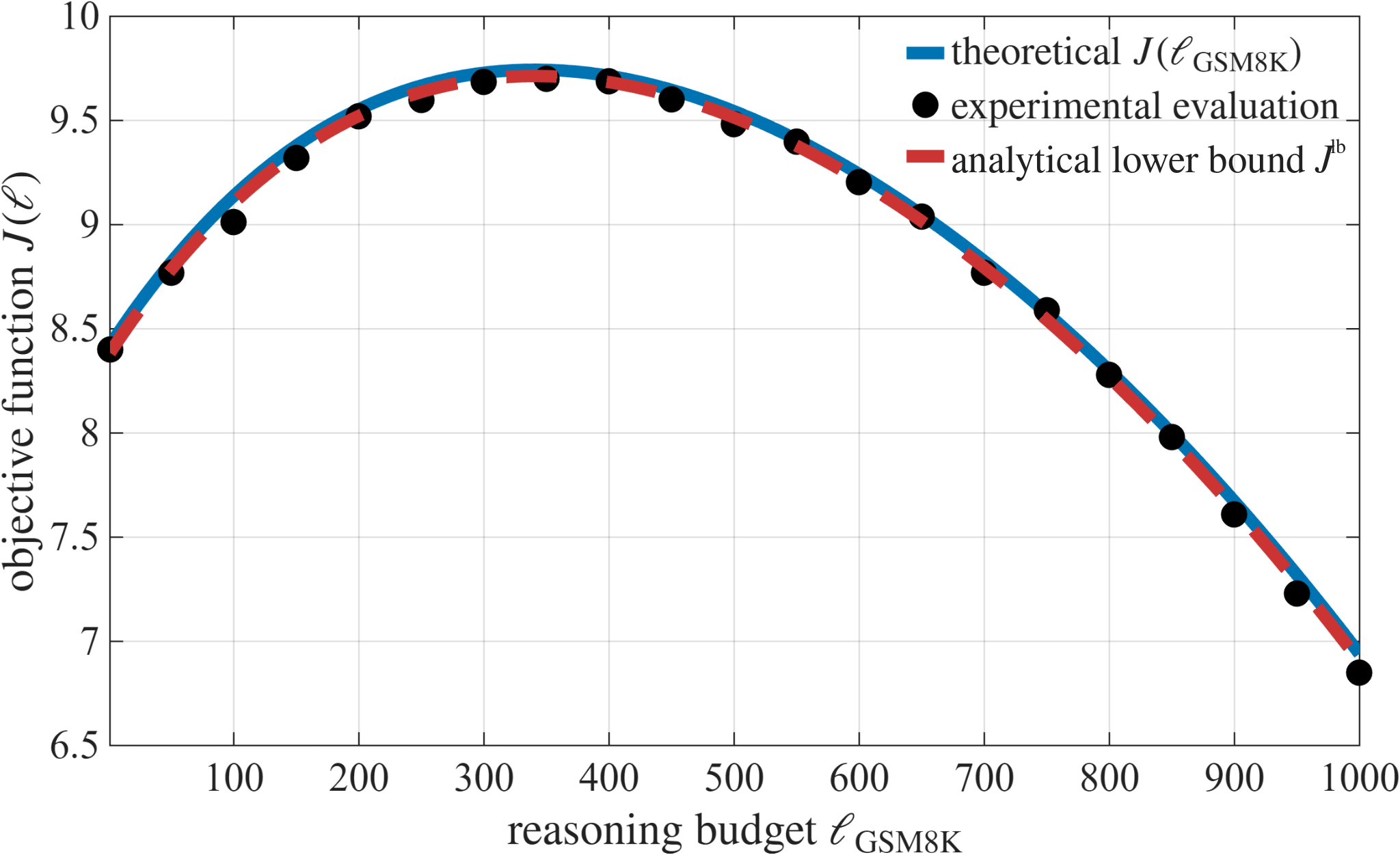}\vspace{-0.35cm}

\caption{Theoretical and experimental utility versus the GSM8K
reasoning-token budget, with other budgets fixed at their optimum.
The dashed curve is the rounding lower bound $J^{\mathrm{lb}}$
of~\eqref{eq:lower_bound_int}, evaluated at each value of
$\ell_{\mathrm{GSM8K}}$. Experimental points average 3 independent
runs of 500 arrivals each.}

\label{fig:GSM8K_sweep}\vspace{-0.4cm}
\end{figure}

Fixing other budgets at their optima, we vary $\ell_{\mathrm{GSM8K}}$ from $0$ to $1000$ in Fig.~\ref{fig:GSM8K_sweep}. Utility is unimodal, peaking near $340$, consistent with the analytical optimum $340.5$: accuracy initially outweighs delay, then saturates as queueing costs grow. The rounding lower bound from Subsection~\ref{sec:integer_impl} is close to the theoretical curve. The experimental mean from three runs of 500 arrivals per budget follows the predicted utility, with small sampling and fitting deviations. This experiment isolates a single decision variable while holding the other five task budgets at their optimized values. The agreement between the peak in the theoretical curve and the peak of the measured response therefore provides a direct check of the budget allocation, rather than only a comparison of whole-policy performance. In the low-budget region, increased response accuracy dominates service-time costs whereas after saturation, further reasoning mainly adds both direct service time and waiting time.

\subsubsection{Sensitivity to the Query Arrival Rate}

\begin{figure}[!t]
    \centering
    \subfloat[]{%
        \includegraphics[width=0.31\columnwidth]{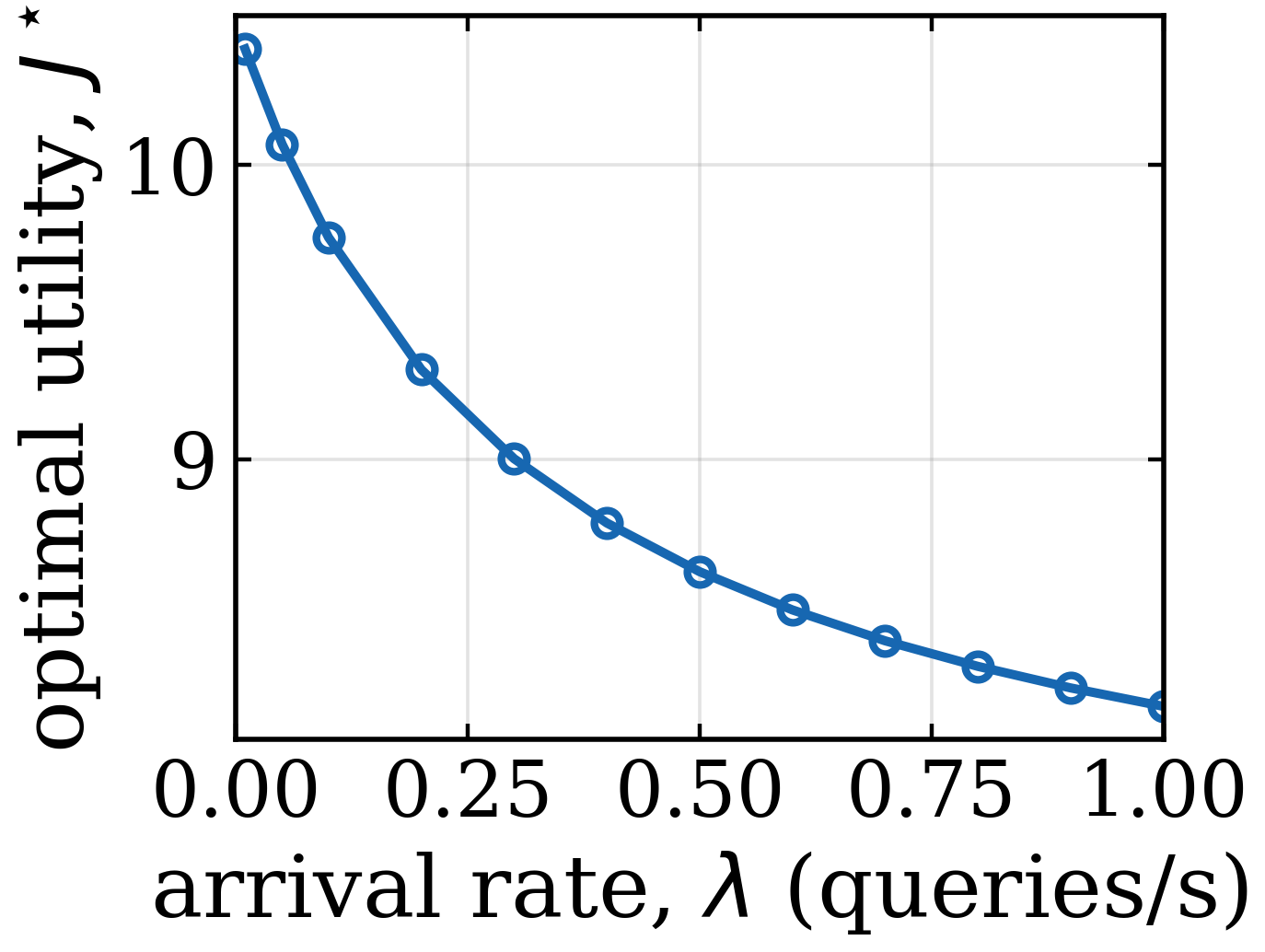}
        \label{fig:lambda_utility}
    }\hfill%
    \subfloat[]{%
        \includegraphics[width=0.31\columnwidth]{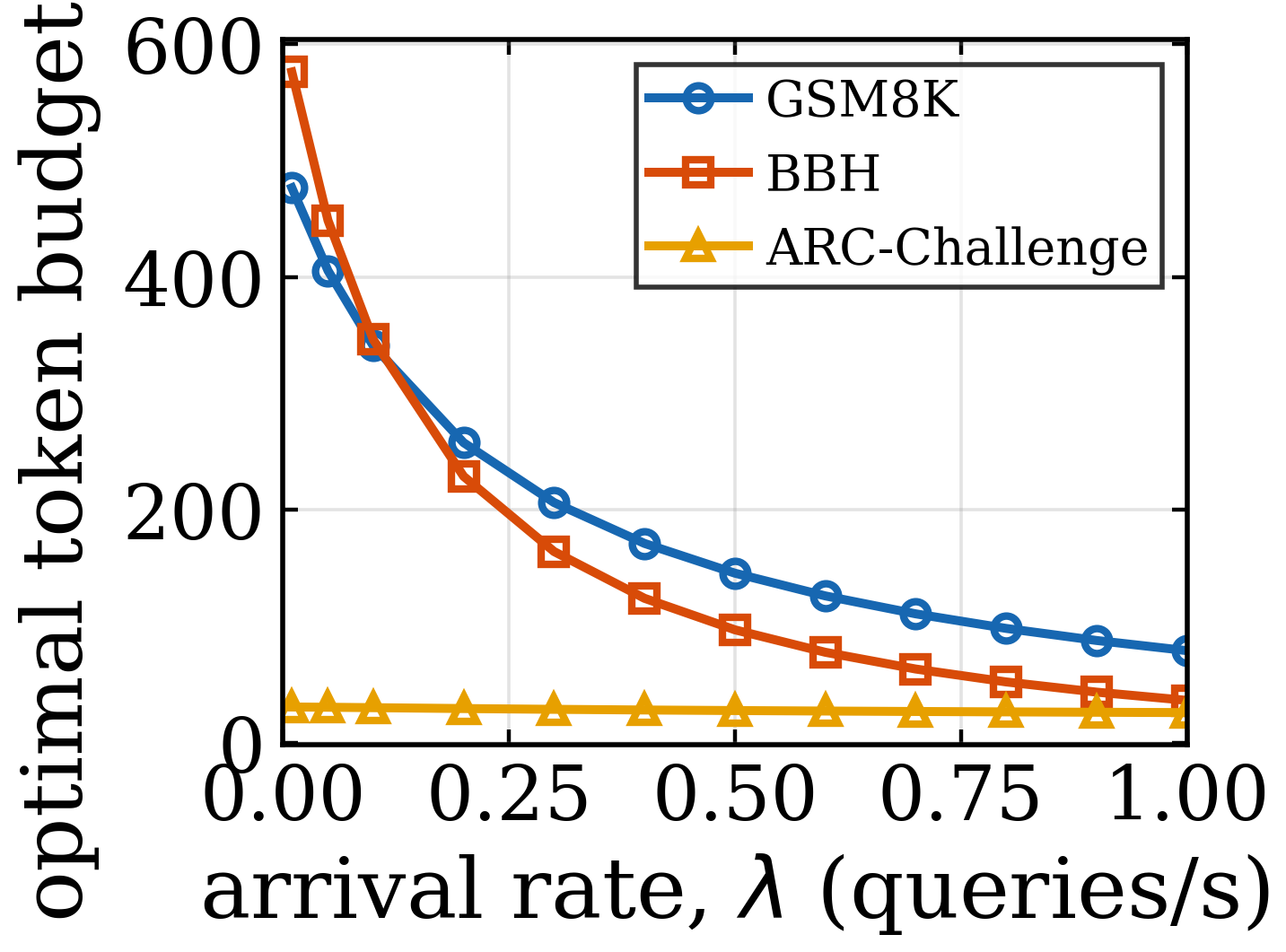}
        \label{fig:lambda_budgets}
    }\hfill%
    \subfloat[]{%
        \includegraphics[width=0.31\columnwidth]{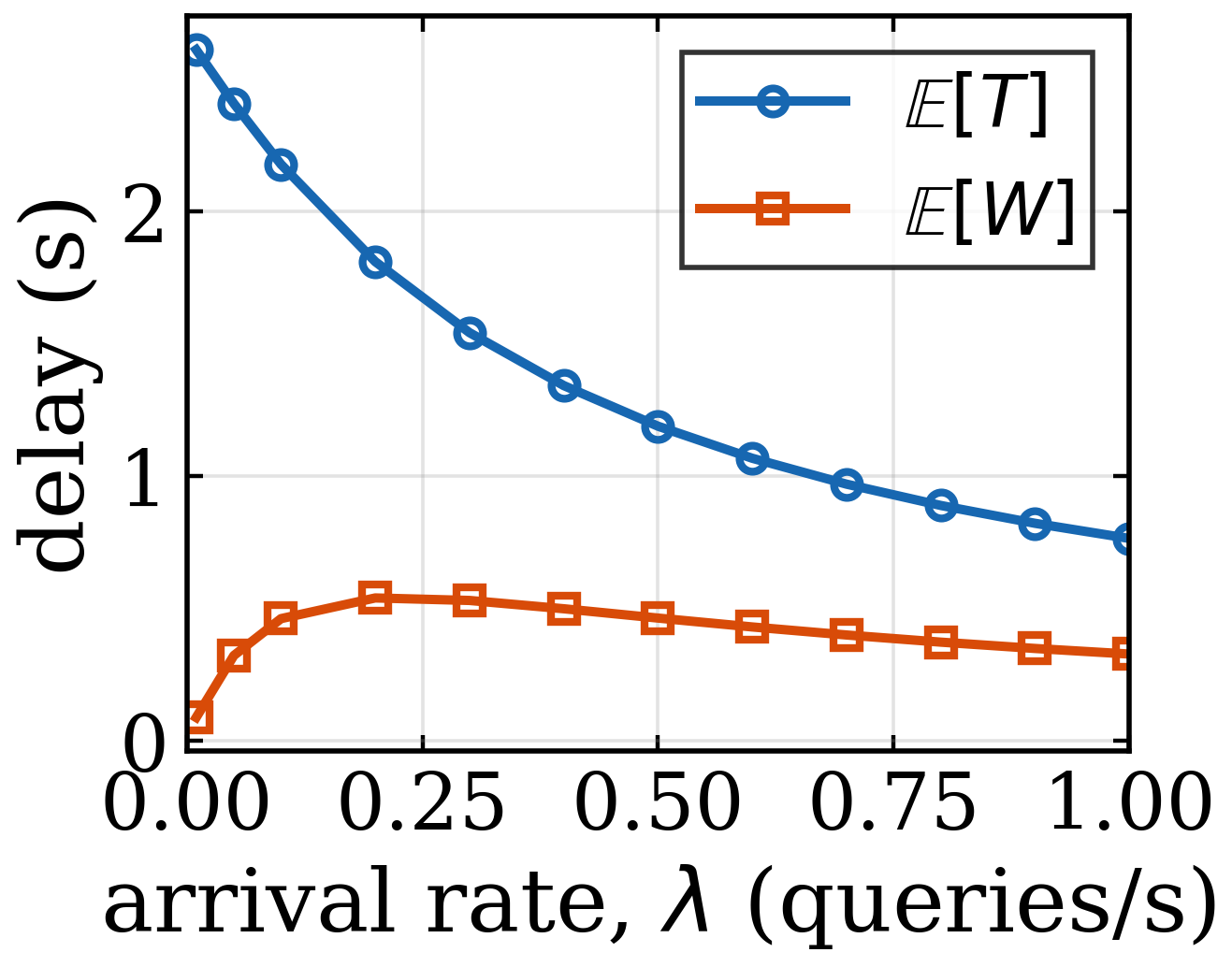}
        \label{fig:lambda_delays}
    }%
    \vspace{-0.15cm}
    \caption{Single-server policy versus the arrival rate
    $\lambda$: (a) optimal utility $J^\star$,
    (b) optimal budgets, and (c) mean system time
    $\mathbb{E}[T]$ and waiting time $\mathbb{E}[W]$.}
    \label{fig:lambda_sweep}
    \vspace{-0.5cm}
\end{figure}

As $\lambda$ increases from $0.01$ to $1$ query/s, Fig.~\ref{fig:lambda_sweep} shows decreasing optimal utility and smaller GSM8K and BBH budgets. ARC-Challenge changes moderately, while AIME, GPQA, and CRUXEval remain at zero. Notably, mean system time decreases with arrival rate because the optimizer reduces service times enough to offset growing congestion. Waiting time initially increases and subsequently decreases. These are load-adaptive \emph{static} budgets: no instantaneous queue state is used. This behavior differs from a policy that keeps token budgets fixed as traffic grows. Under a fixed service-time distribution, higher arrival rates raise utilization and mean waiting time. Our optimizer instead recomputes service requirements when the offered load changes, and can reduce average latency despite the increased request rate. The observed effect is thus a property of load-responsive reasoning allocation, not of a faster physical server.

\subsubsection{Sensitivity to the Accuracy--Latency Weight}

\begin{figure}[!t]
    \centering
    \subfloat[]{%
        \includegraphics[width=0.31\columnwidth]{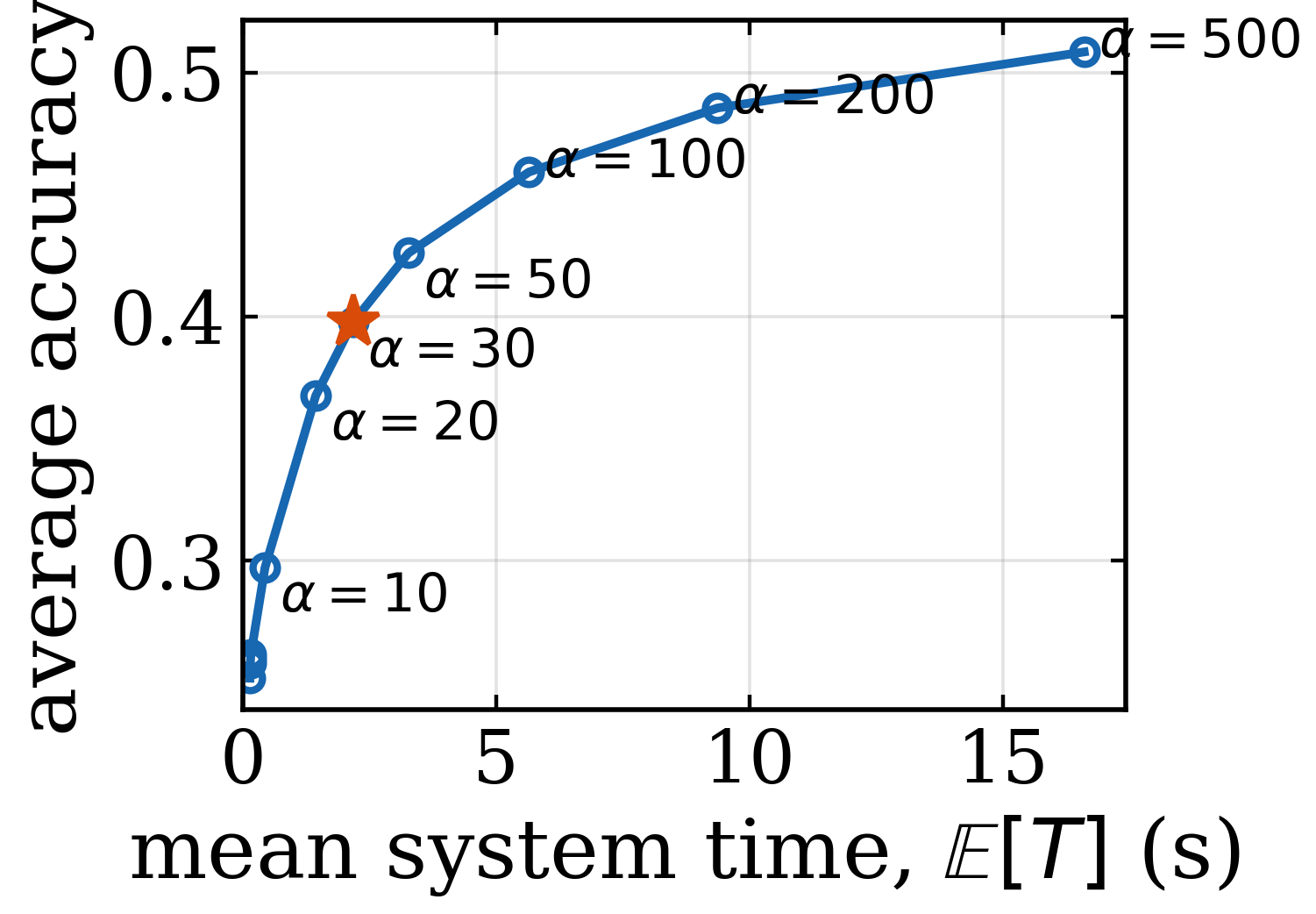}
        \label{fig:alpha_utility}
    }\hfill%
    \subfloat[]{%
        \includegraphics[width=0.31\columnwidth]{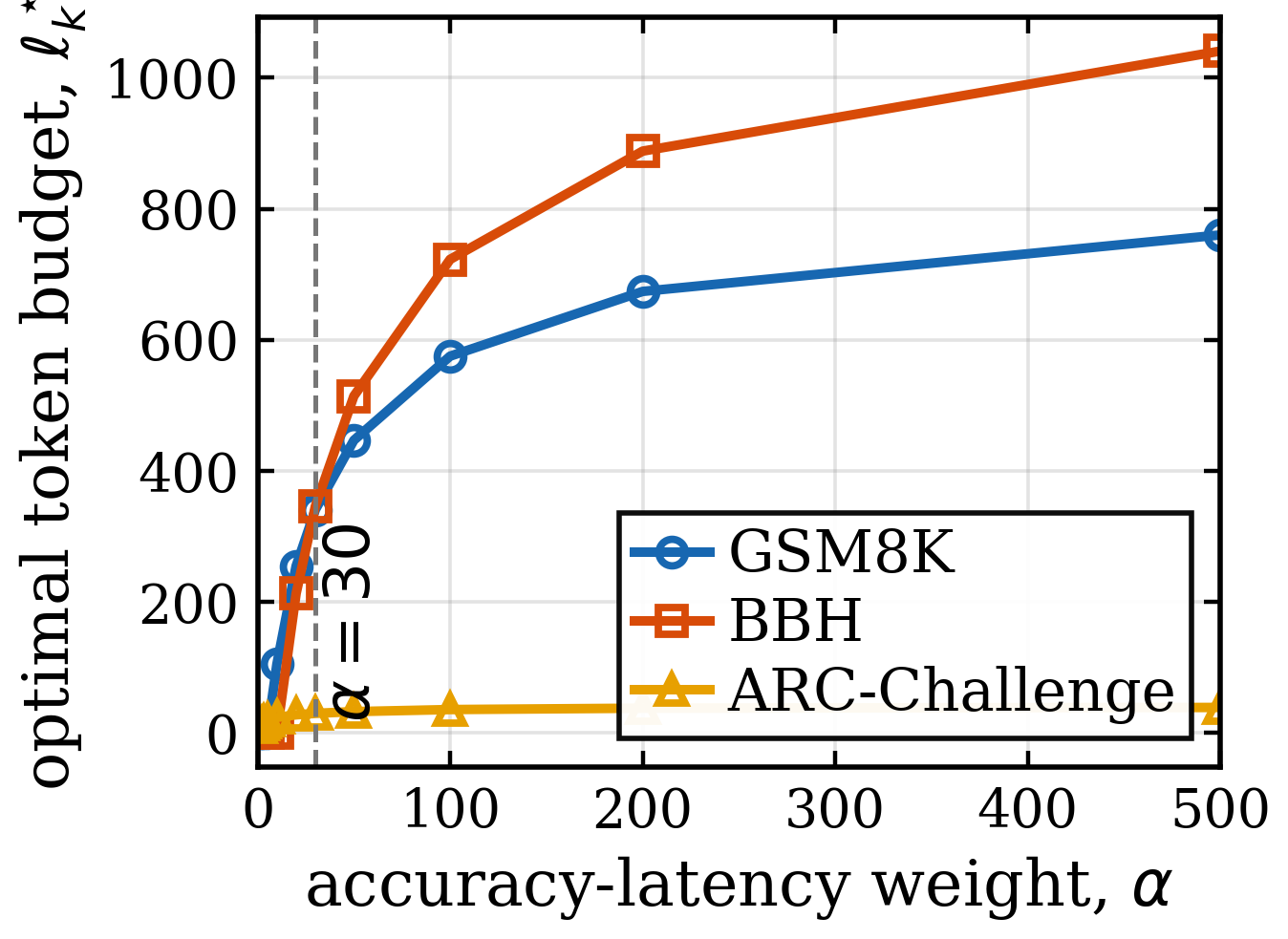}
        \label{fig:alpha_budgets}
    }\hfill%
    \subfloat[]{%
        \includegraphics[width=0.31\columnwidth]{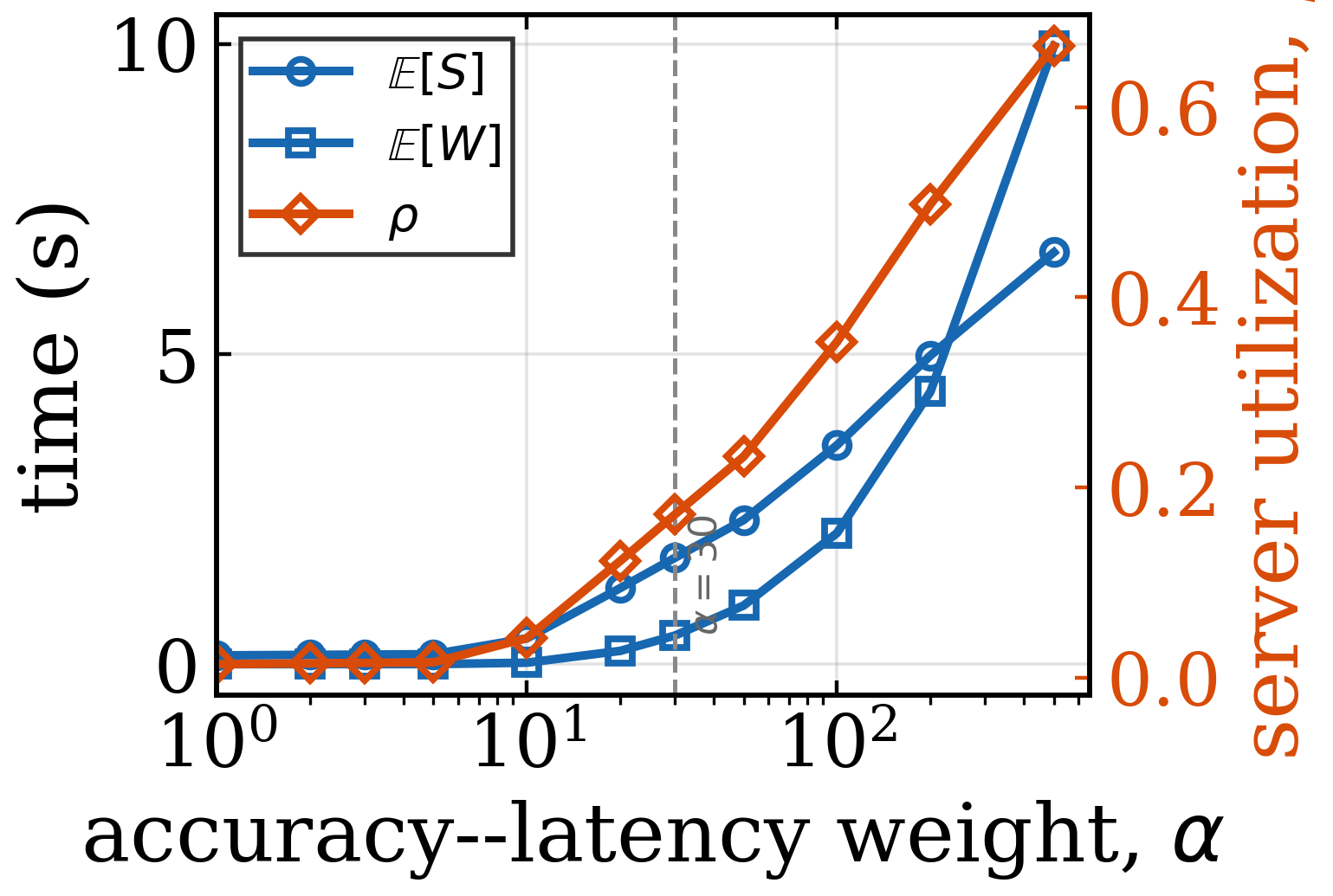}
        \label{fig:alpha_delays}
    }%
    \vspace{-0.15cm}
    \caption{Single-server policy versus the weight $\alpha$ for $\lambda=0.1$: (a) average accuracy versus mean system time, (b) optimal budgets for the selected GSM8K, BBH, and ARC-Challenge classes, and (c) mean service time, mean waiting time, and utilization. The star and dashed lines mark $\alpha=30$.}\label{fig:alpha_sweep}\vspace{-0.5cm}
\end{figure}

At $\lambda=0.1$, varying $\alpha$ from $1$ to $500$ traces the accuracy--latency frontier in Fig.~\ref{fig:alpha_sweep}(a): larger weights yield higher accuracy at increasing delay and diminishing returns. Fig.~\ref{fig:alpha_sweep}(b) shows nondecreasing optimal budgets for GSM8K, BBH, and ARC-Challenge. At small $\alpha$ only ARC-Challenge receives tokens. GSM8K and BBH become active near $\alpha=6$ and $10$, respectively. Other tasks may become active at larger weights. As shown in Fig.~\ref{fig:alpha_sweep}(c), mean service time, waiting time, and utilization increase with $\alpha$, with queueing delay growing rapidly near the stability boundary.

\subsection{Multi-Server Experiments}
\label{sec:multi_server_results}
We deploy three models on separate A100 GPUs: Qwen3-8B \cite{qwen3_report}, OLMo-3-7B-Think \cite{olmo3_report}, and DeepSeek-R1-Distill-Qwen-7B \cite{deepseek_r1}, with $\lambda=0.2$ and $\alpha=200$. Real-system experiments compare the theoretical predictions for state-independent routing with measured utilities and directly evaluate state-dependent policies. Event-driven simulations enable repeated budget updates without additional LLM inference.

\subsubsection{Model Fitting Across Heterogeneous Servers}
\begin{figure}[!t]
\centering
\includegraphics[width=0.49\textwidth]{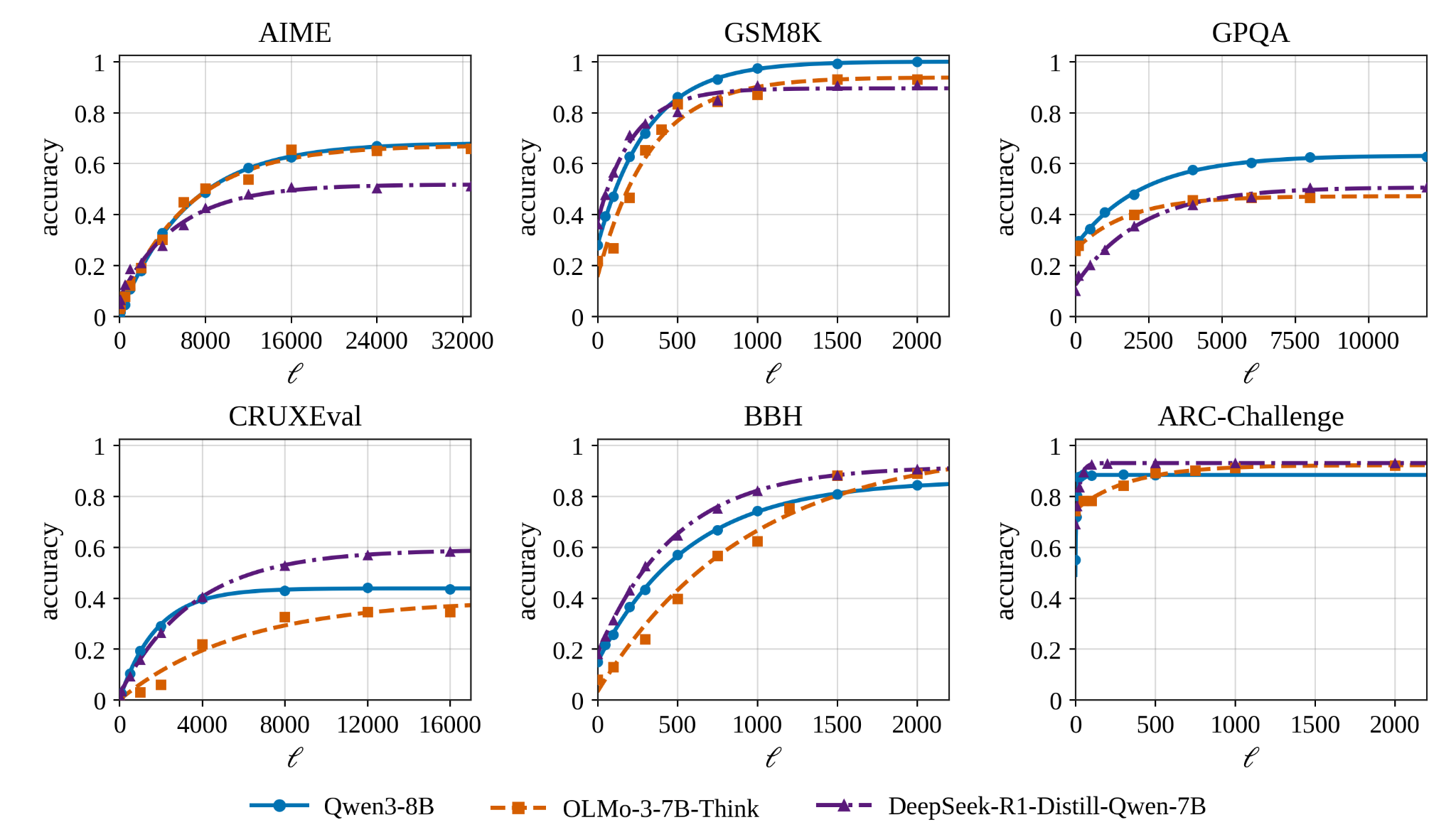}\vspace{-0.35cm}
\caption{Measured accuracy (markers) and fitted model $p_{ij}(\ell)$ (curves)
versus the budget $\ell$ for each task and server.}
\label{fig:three_model_accuracy}\vspace{-0.5cm}
\end{figure}

\begin{figure}[!t]
\centering
\includegraphics[width=0.49\textwidth]{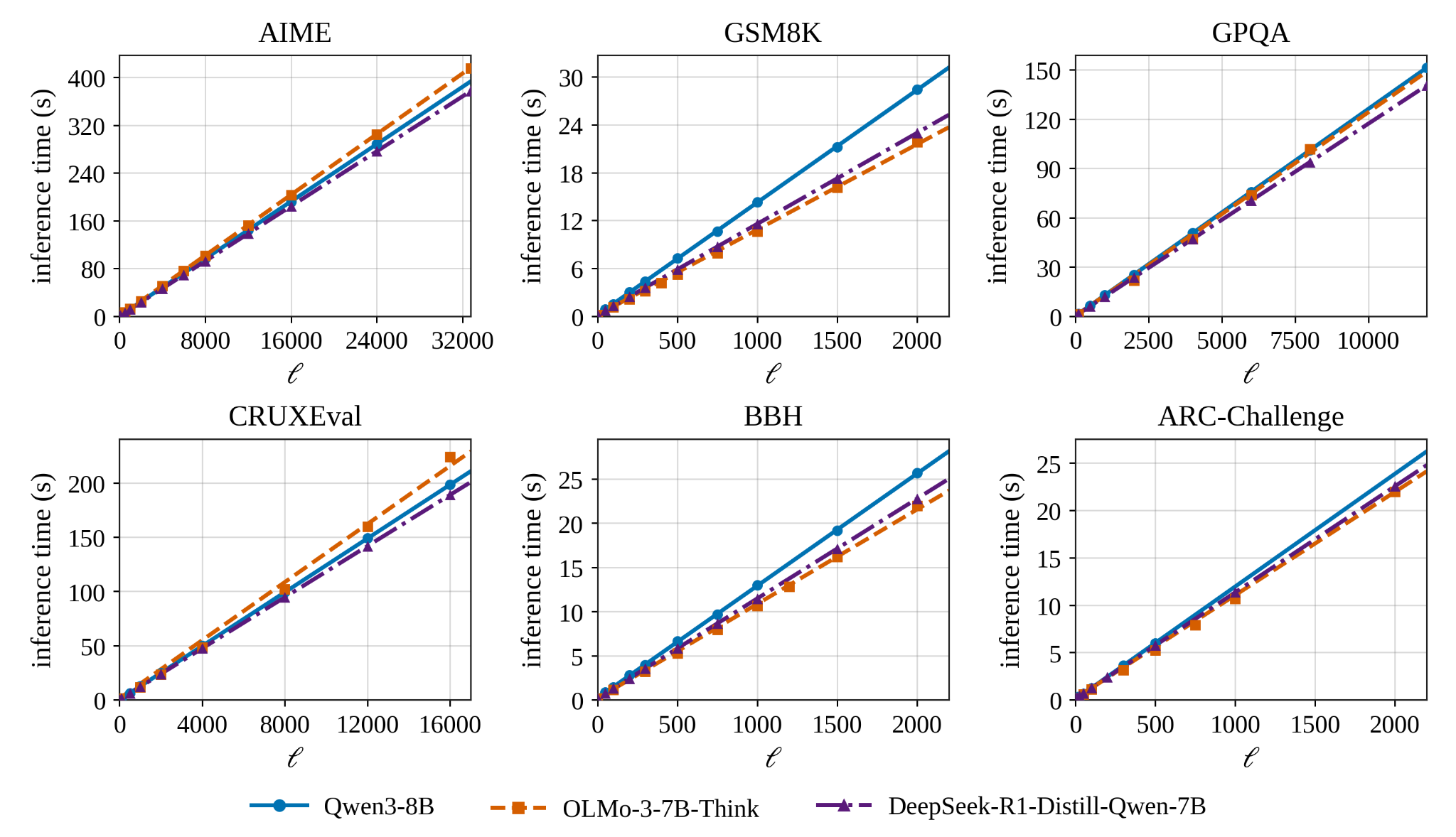}\vspace{-0.35cm}
\caption{Measured service time (markers) and fitted model $t_{ij}(\ell)$
(lines) versus the budget $\ell$ for each task and server.}
\label{fig:three_model_latency}\vspace{-0.5cm}
\end{figure}

For every task--server pair, we fit accuracy and affine service time using the single-server profiling procedure. Table~\ref{tab:multi_fit} and Figs.~\ref{fig:three_model_accuracy}--\ref{fig:three_model_latency} show substantial heterogeneity. Qwen3-8B has the highest saturation accuracy on GSM8K and GPQA, OLMo-3-7B-Think on BBH, and DeepSeek-R1-Distill-Qwen-7B on CRUXEval and ARC-Challenge. The curvature $b_{ij}$ and per-token latency $c_{ij}$ also vary, motivating joint routing and budgeting. For example, the DeepSeek model improves rapidly on GSM8K and BBH at small budgets, while Qwen3-8B requires more tokens to approach its saturation accuracy. Consequently, choosing a server solely by its maximum accuracy can differ markedly from routing with a jointly optimized budget and load.

\begin{table}[!t]
\centering
\caption{Fitted accuracy and service-time parameters for the three server models.}
\label{tab:multi_fit}
\begingroup
\footnotesize
\setlength{\tabcolsep}{2pt}
\renewcommand{\arraystretch}{1.08}

\begin{tabular*}{\columnwidth}{@{\extracolsep{\fill}}lccccc@{}}
\hline
Dataset & $A_{ij}$ & $b_{ij}$ & $D_{ij}$ & $t_{0,ij}$ & $c_{ij}$ \\
\hline
\multicolumn{6}{@{}l}{\textbf{Qwen3-8B}} \\
AIME          & 0.6808 & $1.59\!\times\!10^{-4}$ & 0      & 0.1380 & 0.0120 \\
GSM8K         & 0.7230 & $3.20\!\times\!10^{-3}$ & 0.2770 & 0.1459 & 0.0141 \\
GPQA          & 0.3552 & $4.41\!\times\!10^{-4}$ & 0.2760 & 0.1674 & 0.0126 \\
CRUXEval      & 0.4379 & $5.63\!\times\!10^{-4}$ & 0      & 0.0176 & 0.0124 \\
BBH           & 0.7146 & $1.75\!\times\!10^{-3}$ & 0.1480 & 0.2073 & 0.0127 \\
ARC-Challenge & 0.3933 & $1.66\!\times\!10^{-1}$ & 0.4900 & 0.0581 & 0.0119 \\
\hline
\multicolumn{6}{@{}l}{\textbf{OLMo-3-7B-Think}} \\
AIME          & 0.6447 & $1.58\!\times\!10^{-4}$ & 0.0257 & 0.1386 & 0.0127 \\
GSM8K         & 0.7840 & $3.03\!\times\!10^{-3}$ & 0.1539 & 0.1393 & 0.0107 \\
GPQA          & 0.2102 & $5.56\!\times\!10^{-4}$ & 0.2612 & 0.1556 & 0.0124 \\
CRUXEval      & 0.3943 & $1.69\!\times\!10^{-4}$ & 0      & 1.3266 & 0.0134 \\
BBH           & 0.9684 & $1.06\!\times\!10^{-3}$ & 0.0316 & 0.1493 & 0.0107 \\
ARC-Challenge & 0.1761 & $2.92\!\times\!10^{-3}$ & 0.7459 & 0.1504 & 0.0109 \\
\hline
\multicolumn{6}{@{}l}{\textbf{DeepSeek-R1-Distill-Qwen-7B}} \\
AIME          & 0.4468 & $1.86\!\times\!10^{-4}$ & 0.0705 & 0.1652 & 0.0115 \\
GSM8K         & 0.5253 & $4.53\!\times\!10^{-3}$ & 0.3694 & 0.1616 & 0.0114 \\
GPQA          & 0.3842 & $4.49\!\times\!10^{-4}$ & 0.1224 & 0.1775 & 0.0117 \\
CRUXEval      & 0.5701 & $2.81\!\times\!10^{-4}$ & 0.0198 & 0.1977 & 0.0118 \\
BBH           & 0.7367 & $2.04\!\times\!10^{-3}$ & 0.1805 & 0.1683 & 0.0113 \\
ARC-Challenge & 0.2492 & $3.93\!\times\!10^{-2}$ & 0.6806 & 0.1462 & 0.0112 \\
\hline
\end{tabular*}

\par\vspace{3pt}
\parbox{\columnwidth}{%
\raggedright
\textit{Note:} The accuracy offsets and amplitudes are probabilities, $b_{ij}$ is measured per reasoning token, $t_{0,ij}$ is measured in seconds, and $c_{ij}$ is measured in seconds per reasoning token.}
\endgroup
\end{table}

\subsubsection{Real-System Evaluation of Routing and Token-Allocation Policies}
\label{sec:real_system_eval}
We compare optimized static routing with uniform routing and
join-the-shortest-queue, and evaluate a task-aware dynamic
policy that uses estimated unfinished work and budgets calibrated
under that policy. The dynamic and optimized static policies
differ in both routing and budget allocation. All policies are evaluated
at $\lambda=0.2$ queries/s and $\alpha=200$ using the fitted profiles
in Table~\ref{tab:multi_fit}.

\begin{figure}[!t]
\centering
\includegraphics[width=0.49\textwidth]{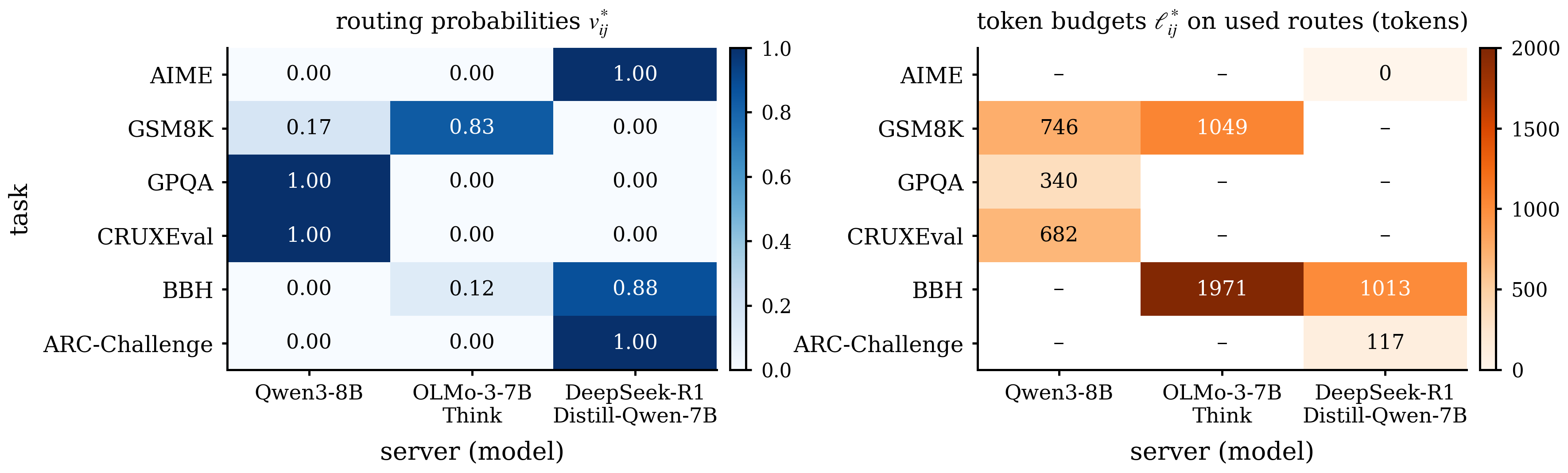}\vspace{-0.35cm}
\caption{Optimized static policy for the real deployment: routing
probabilities $v_{ij}^\star$ (left) and budgets $\ell_{ij}^\star$ on the
used routes (right).}
\label{fig:opt_heatmaps}\vspace{-0.5cm}
\end{figure}

Applying Algorithm~\ref{alg:multi_alt} produces the routing probabilities
and integer reasoning-token budgets shown in Fig.~\ref{fig:opt_heatmaps}.
Four task types are assigned to one server, whereas GSM8K and BBH are
split between two servers. GSM8K is routed to Qwen3-8B with probability
$0.1664$ and a budget of $746$ tokens, or to OLMo-3-7B-Think with
probability $0.8336$ and a budget of $1049$ tokens. BBH is assigned to
OLMo-3-7B-Think with probability $0.1224$ and $1971$ tokens, and to
DeepSeek-R1-Distill-Qwen-7B otherwise with $1013$ tokens. GPQA and
CRUXEval use Qwen3-8B with budgets of $340$ and $682$ tokens,
respectively; ARC-Challenge and AIME use DeepSeek with budgets of $117$
and zero tokens. In particular, CRUXEval is not routed to the model
with its highest fitted saturation accuracy, illustrating how
queueing load and service time affect model selection.

We compare this policy with three alternatives. Under \emph{uniform
random routing}, every task is sent to each server with probability
$1/M$, and the budgets are optimized separately for the resulting
server arrival rates $\lambda/M$. Under \emph{join-the-shortest-queue}
(JSQ), an arrival is routed to the server with the fewest requests. Because routing changes the server-specific arrival rates
and task mixtures, JSQ budgets are updated using empirical estimates
of these quantities in \eqref{eq:serverwise_token_update}. In the real
deployment, we initialize JSQ with the budgets optimized for uniform
routing and perform three such updates.

The fourth policy, \emph{task-aware dynamic routing}, is a greedy queue-aware rule that we construct for this comparison, motivated by latency-aware routing for heterogeneous LLM pools~\cite{patel2026latencyrouting}. Unlike the router of~\cite{patel2026latencyrouting}, which predicts the time to first token of a batched serving engine, it uses the unfinished work of each FIFO server and the budgets obtained from \eqref{eq:serverwise_token_update}. It accounts for both task-dependent response accuracy and the instantaneous
workload at each server. Specifically, a type-$i$ query arriving at time $t$ is routed to
\vspace{-0.2cm}
\begin{equation}
j^\star\in\arg\max_j
\left\{
\alpha p_{ij}(\ell_{ij})
-B_j(t)-t_{ij}(\ell_{ij})
\right\},
\label{eq:task_aware_dynamic_routing}
\vspace{-0.25cm}
\end{equation}
where $B_j(t)$ denotes the unfinished work at server $j$, corresponding to the arriving query's waiting time under sequential FIFO service. As with JSQ, we initialize the token budgets using the budgets optimized for uniform random routing and perform three rounds of budget updates. At each round, we estimate the server-specific arrival rates and task mixtures under the current routing policy and update the token budgets by solving \eqref{eq:serverwise_token_update}. Unlike optimized static routing, this policy uses instantaneous queue-state information to make routing decisions. However, the decision is myopic, as it does not account for the delay imposed on future arrivals.

Each policy is evaluated in five independent real-system runs of
$1000$ arrivals, with utility computed from measured response times
and answer correctness. Theoretical utility is also calculated from
Lemma~\ref{lem:multi_server_objective} for optimized static and
uniform random routing using the fitted accuracy and service-time
profiles. These policies use state-independent routing, and hence the Poisson-splitting assumption of the model applies.

\begin{remark}
\label{rem:jsq_poisson}
JSQ and task-aware dynamic routing depend on instantaneous queue
states where their individual server-arrival processes need not be
independent Poisson processes. Therefore, the per-server
$\mathrm{M}/\mathrm{G}/1$ formulas are not used as exact analytical
utility predictions for these policies. Their empirical
server-specific arrival rates and task mixtures may nevertheless
inform approximate budget updates.
\end{remark}

\begin{figure}[!t]
\centering
\includegraphics[width=0.7\columnwidth]{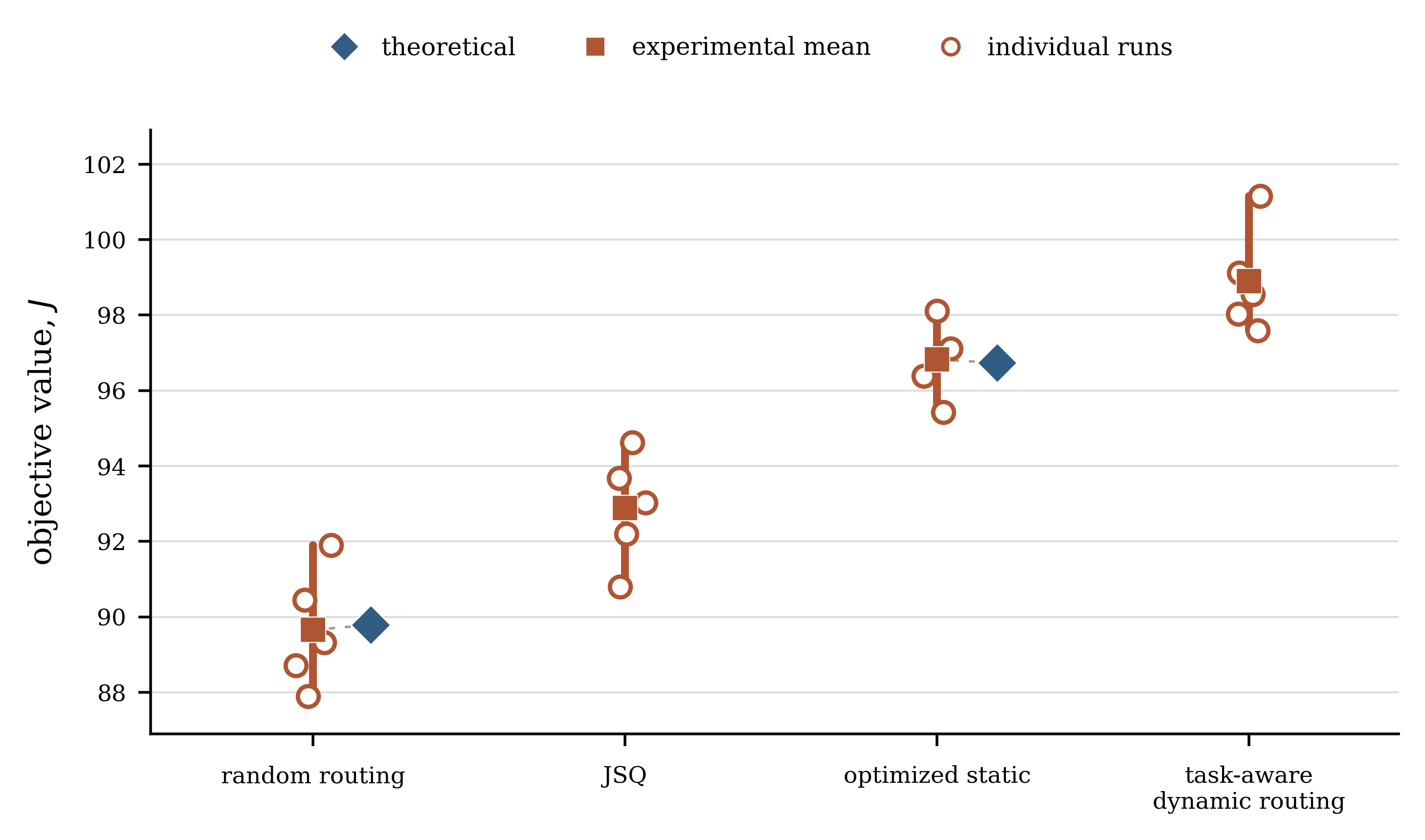}\vspace{-0.20cm}
\caption{Theoretical and measured utility $J$ in the real deployment.
Blue diamonds denote fitted-model predictions for optimized static
and random routing only. Orange squares denote measured means, open
circles denote individual runs, and horizontal lines show the
minimum-to-maximum ranges over five runs per policy. Confidence
intervals are reported in the text.}
\label{fig:strategy_plots}\vspace{-0.5cm}
\end{figure}

Fig.~\ref{fig:strategy_plots} reports the measured utilities. The
means and $95\%$ Student-$t$ confidence intervals are
$98.91\pm1.73$ for task-aware dynamic routing,
$96.85\pm1.24$ for optimized static routing,
$92.87\pm1.82$ for JSQ, and $89.65\pm1.97$ for uniform
random routing. Relative to optimized static routing, task-aware
dynamic routing improves the measured mean utility by $2.06$ units,
or approximately $2.1\%$; the approximate $95\%$ Welch confidence
interval for this difference is $2.06\pm1.80$. Optimized static
routing exceeds JSQ and random routing by $3.98\pm1.9$ and
$7.20\pm2.00$ utility units, respectively, using the reported
$95\%$ Welch confidence intervals for these differences.

For optimized static and random routing, the fitted queueing model
predicts utilities of $96.74$ and $89.78$, respectively. Both
predictions lie within the corresponding confidence intervals for
the experimental means. This agreement supports the fitted model
for state-independent routing at the tested operating point, while
remaining conditional on the deterministic service-time
approximation. No analytical predictions are assigned to JSQ or task-aware dynamic routing (Remark~\ref{rem:jsq_poisson}).

At this operating point, optimized static routing achieves higher
measured mean utility than the tested uniform and
join-the-shortest-queue policies. The task-aware dynamic policy
achieves a further increase of 2.06 utility units relative to
optimized static routing. This comparison combines the use of
queue-state information and policy-specific budgets.
Estimating the contribution of the workload term requires holding
the budgets and test workload fixed while changing the routing
score. The dynamic policy requires current unfinished-work
estimates, whereas the optimized static policy can be computed
offline. The following simulation study examines how these
comparisons change with arrival rate and how dynamic routing is
affected by budget initialization.

\subsubsection{Simulation Study: Dynamic Routing and Iterative Token Updates}
\label{subsec:dynamic_simulation}
We use event-driven FIFO simulation with the fitted parameters, $\alpha=200$, $\delta=0.05$, and $\lambda\in\{0.1,0.2,0.3,0.4\}$ queries/s to examine the effects of arrival rate and budget initialization beyond the real-system operating point. Each run contains $100{,}000$ arrivals (discarding $2{,}000$ warm-up arrivals); results for dynamic policies average three runs. We compare optimized static routing, JSQ, accuracy-greedy routing (assigning each type to the server with the highest current fitted accuracy and reoptimizing budgets until stable), and the task-aware dynamic policy in \eqref{eq:task_aware_dynamic_routing}, which is motivated by \cite{patel2026latencyrouting}.

For JSQ and task-aware dynamic routing, each iteration estimates $\lambda_j$ and $q_{ij}$, obtains $\breve{\boldsymbol\ell}^{(n)}$ from \eqref{eq:serverwise_token_update}, and applies the damped update $\boldsymbol\ell^{(n+1)}=(1-\gamma)\boldsymbol\ell^{(n)}+\gamma\breve{\boldsymbol\ell}^{(n)}$, $\gamma=0.5$. Inactive routes retain their budgets. We perform 12 updates from zero and uniform-routing budget initializations.

\begin{figure}[!t]
    \centering
    \includegraphics[width=0.69\columnwidth]{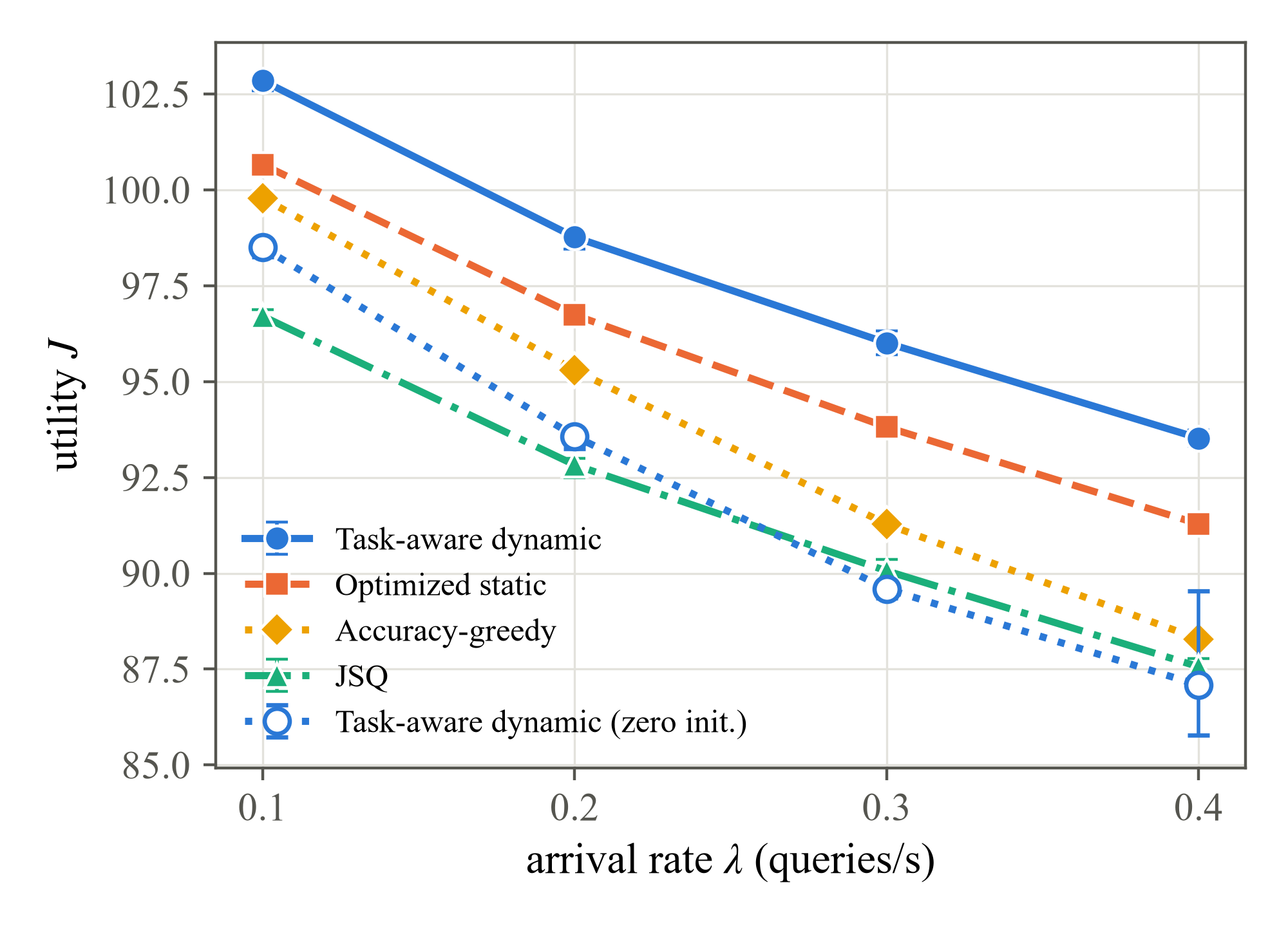}
    \vspace{-0.4cm}
    \caption{Utility $J$ versus the arrival rate $\lambda$ with the
    parameters of Table~\ref{tab:multi_fit} and $\alpha=200$. For the dynamic
    policies, error bars show the minimum-to-maximum range over three runs.
    Task-aware dynamic routing is shown for both budget initializations.}
    \label{fig:real_profile_lambda_sweep}
    \vspace{-0.5cm}
\end{figure}

In Fig.~\ref{fig:real_profile_lambda_sweep}, the optimized static policy exceeds JSQ by $3.7$--$4.0$ utility units and accuracy-greedy routing by $0.9$--$3.0$. At $\lambda=0.2$, task-aware dynamic, static, accuracy-greedy, and JSQ utilities are $98.77$, $96.74$, $95.30$, and $92.83$. JSQ reduces mean response time from the static policy's $10.0$ to $7.3$\,s but lowers accuracy from $0.534$ to $0.501$. In simulation, well-initialized task-aware dynamic routing attains the static policy's accuracy with $8.0$\,s mean response time, yielding $2.0$--$2.2$ more utility units (about $2\%$). This simulated utility ($98.77$ at $\lambda=0.2$) is close to the measured dynamic-routing deployment mean ($98.91$), but it is not an independent theoretical queueing prediction; the $8.0$\,s delay is a simulation result and is not inferred from the deployment utility.

\begin{figure}[!t]
    \centering
    \includegraphics[width=0.69\columnwidth]{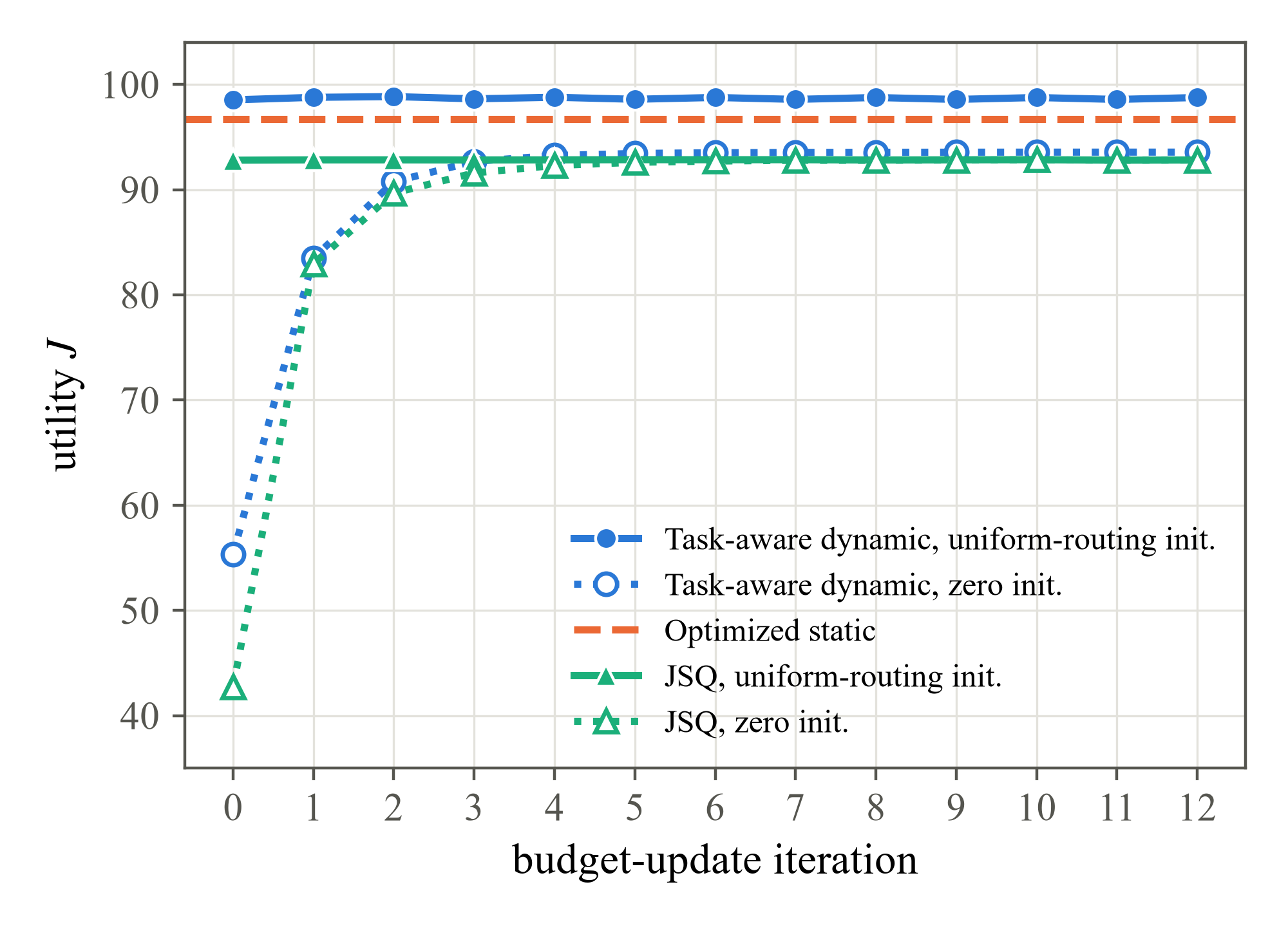}
    \vspace{-0.4cm}
    \caption{Utility $J$ versus the budget-update iteration at $\lambda=0.2$ and $\alpha=200$ for both dynamic policies, each started from zero budgets and from those optimized for uniform routing. The dashed line is the optimized static utility.
    } \label{fig:policy_update_convergence}
    \vspace{-0.5cm}
\end{figure}

Fig.~\ref{fig:policy_update_convergence} shows that JSQ converges to $92.8$ from zero budgets in about seven updates and is nearly initialization-independent. Task-aware dynamic routing reaches $98.6$--$98.8$ with uniform-routing initialization but only $93.6$ from zero. The latter can suppress useful routes before their budgets are optimized. In fact, when a route is unattractive with its current budget, it may receive no traffic, preventing the empirical mixture from identifying a useful budget for that route. With zero initialization, the dynamic policy falls below optimized static and accuracy-greedy routing across all simulated rates and below JSQ on average at $\lambda\geq0.3$. The largest run-to-run range is $3.8$ at $\lambda=0.4$. By contrast, JSQ is relatively insensitive to budget initialization because its routing rule depends on queue lengths rather than on the task-specific accuracy profile. Moreover, the $\mathrm{M}/\mathrm{G}/1$ update does not exactly describe state-dependent arrivals (Remark~\ref{rem:jsq_poisson}), so utility need not increase monotonically as under Algorithm~\ref{alg:multi_alt}.

\vspace{-0.2cm}
\section{Conclusion}
We developed queueing-aware reasoning-token allocation for heterogeneous LLM services. For one FIFO server, the relaxed optimum is unique where the fixed-point method has a restrictive sufficient contraction test, while projected gradient has a guaranteed step-size bound. For multiple servers, alternating optimization combines
globally $\varepsilon$-optimal fixed-budget routing,
using the branch-and-bound method of~\cite{ji2012sum},
with independent strictly concave server-wise budget
updates and exact projections, while preserving
feasibility and nondecreasing utility. Single-server tests favor optimized over uniform budgets. In the three-server deployment, optimized static routing exceeds random routing and JSQ, while task-aware dynamic routing with policy-specific budgets achieves a higher mean utility than optimized static routing. Theoretical utilities under the fitted queueing model are reported only for state-independent routing; JSQ and task-aware dynamic routing are compared through measured utility and simulation. The simulation study additionally evaluates accuracy-greedy routing and the effect of dynamic-policy initialization. Extending joint routing and budgeting to nonstationary workloads and batched inference remains future work.
\vspace{-0.3cm}
\section*{Acknowledgment}
The authors thank Recep Can Yavas for Recep's Paper Reviewer v3.3.1, whose review of the manuscript provided useful feedback. 
OpenAI’s GPT-6.2 Astra and Anthropic's Claude Fable 5.2 assisted with \LaTeX{} formatting, drafting, and editing, and with writing the numerical code. The authors independently verified the derivations and simulations, revised the manuscript, and take full responsibility for its final content.

\vspace{-0.3cm}
\bibliographystyle{IEEEtran}
\bibliography{references}

\end{document}